\UseRawInputEncoding
\documentclass[journal]{IEEEtran}
\usepackage{amsmath, amsfonts}
\usepackage{algorithm}
\usepackage{array}
\usepackage[caption = false, font = footnotesize, labelfont = rm, textfont = rm]{subfig}
\usepackage{textcomp}
\usepackage{stfloats}
\usepackage{url}
\usepackage{verbatim}
\usepackage{graphicx}
\usepackage{cite}
\usepackage{adjustbox}

\usepackage{xcolor}
\usepackage{multirow}
\usepackage{makecell}
\usepackage{amsmath}
\usepackage{algpseudocode}
\usepackage{bm}
\usepackage{booktabs}
\usepackage{hyperref}

\newif\ifshowchanges
\showchangesfalse 
\ifshowchanges
\newcommand{\rev}[1]{{\color{black}#1}}
\newcommand{\revtwo}[1]{{\color{red}#1}}

\else
\newcommand{\rev}[1]{#1}
\newcommand{\revtwo}[1]{#1}
\fi

\begin{document}

\title{PIHG: \rev{Physics-Inspired} Heterogeneous Graph Neural Networks for Multi-band \\Radio Map Prediction}

\author{Xinyue Jiang, Tong Li, Zhu Xiao,~\IEEEmembership{Senior~Member,~IEEE},~Ke~Chen,~\\
Andy Chi Lok TAI,~Zhuo Tang, Kenli Li  
\thanks
{Manuscript received XX XX 2025.

X.~Jiang, T.~Li, Z.~Xiao, Z.~Tang and K.~Li are with the College of Computer Science and Electronic Engineering, Hunan University, Changsha 410082, China~(e-mail:~\{xyuejiang,~zhxiao, tliay, ~ztang,~lkl\}@hnu.edu.cn).

K.~Chen is with Peng Cheng Laboratory, Shenzhen 518066, China~(e-mail:~chenk02@pcl.ac.cn).

Andy Chi Lok TAI is with the Hong Kong Polytechnic University (PolyU), Hong Kong~(e-mail:~andy.tai@cpce-polyu.edu.hk).
}

}

\markboth{IEEE Transactions on Wireless Communications}{}

\maketitle

\begin{abstract}
Radio maps are instrumental in optimizing wireless network performance by providing spatial distributions of signal power. However, predicting multi-band radio maps across diverse environments remains challenging, as propagation behaviors vary significantly with frequency and environmental complexity. \revtwo{Although some existing approaches address this issue by incorporating physical constraints into their loss functions, they operate at a coarse level and struggle to capture fine-grained, non-Euclidean propagation dependencies.} To address these limitations, we propose PIHG, a physics-inspired heterogeneous graph neural network for multi-band radio map prediction. \revtwo{PIHG incorporates physical knowledge into the learning process for coarse-grained radio map estimation and further refines the prediction using a propagation-aware heterogeneous graph that models environment-dependent spatial dependencies among transmitters, receivers, and obstacles.} Extensive experiments on a large-scale multi-band radio map dataset demonstrate that PIHG consistently outperforms state-of-the-art methods in both accuracy and generalization across different frequency bands and environments. \revtwo{The code for PIHG is available at \href{https://github.com/Shirleyue/PIHG}{https://github.com/Shirleyue/PIHG}.}

\end{abstract}

\begin{IEEEkeywords}
Wireless communication, radio map prediction, physical knowledge, heterogeneous graph neural networks.
\end{IEEEkeywords}

\section{Introduction} 
\label{sec1}
\IEEEPARstart{R}{adio} maps describe how wireless signals propagate under various environmental conditions~\cite{8648450, romero2022radio,zhou2023accurate} , including building layouts, materials, and terrain features, and are foundational for tasks such as coverage estimation, interference analysis, handover optimization, and site deployment~\cite{zhang2025decision, pivoto2025comprehensive, liu2024coverage}. Despite their importance, predicting multi-band radio maps across varied scenarios remains challenging. Different frequency bands exhibit distinct propagation behaviors, including diffraction, reflection, scattering, and penetration, resulting in band-specific sensitivities to obstacles and environmental geometry. These effects, combined with variability in transmitter configurations and receiver densities, hinder models from simultaneously achieving high accuracy and robust generalization across heterogeneous environments and frequency ranges. 

Most existing radio map prediction approaches can be categorized into two categories: model-based and data-driven methods. Model-based methods are grounded in physical propagation models, offering interpretability and theoretical foundations~\cite {slam_jsc,8648450,model_Based_jsc}. For instance, Lee \emph{et al.}~\cite{MBI} proposed a log-distance path loss model for Wi-Fi radio map generation. Bazerque \emph{et al.}~\cite{bazerque2011group} proposed a thin-plate spline–based interpolation method with group-Lasso regularization to estimate the spatial distribution of radio frequency power. However, such methods often exhibit limited accuracy due to the simplified assumptions about complex real-world environments. In contrast, data-driven approaches, particularly those based on deep learning, have demonstrated strong potential by learning from data and identifying propagation patterns. Recent studies, including Convolutional Neural Network (CNN)-based architectures such as RadioUNet~\cite{RadioUNet} and PMNet~\cite{PMNet}, as well as generative diffusion models~\cite{RadioDiff,luo2024rm}, have achieved improvements in the prediction accuracy of the radio map. Yet despite their potential, these purely data-driven methods rely heavily on the quantity and quality of training data and lack explicit integration of physical laws. As a result, they often fail to generalize to new scenarios or different frequency bands, limiting their practical applicability.

Integrating physical knowledge with data-driven learning has emerged as a promising direction. Several studies have initially explored physics-informed learning for radio map prediction~\cite{PEFNet,PhyRMDM}. These approaches typically integrate physical knowledge by adding physical constraints to their loss functions. For instance, PEFNet~\cite{PEFNet} incorporates physical loss terms derived from electromagnetic integral equations, and PhyRMDM~\cite{PhyRMDM} employs loss-based alignment to enforce physical consistency between learned representations and propagation principles. Although these methods incorporate physical knowledge as regularization, they operate merely through coarse-grained loss constraints, without explicitly capturing fine-grained physical propagation characteristics through model architecture designs. Such a preliminary integration limits their ability to fully exploit physical knowledge for achieving high-precision and generalizable predictions.


\rev{In this paper, we aim to fully exploit the integration of physical knowledge and data-driven learning for radio map prediction. Specifically, we propose PIHG, a \underline{P}hysics-\underline{I}nspired \underline{H}eterogeneous \underline{G}raph Neural Network for multi-band radio map prediction. PIHG follows a coarse-to-fine paradigm. We first design a coarse-grained estimation module that integrates physical knowledge to produce a propagation-consistent initial radio map. This initial estimate is then refined by a propagation-aware heterogeneous graph neural network, which models environment-dependent spatial dependencies among transmitters, receivers, and obstacles. \revtwo{By combining physics-inspired coarse-grained estimation with heterogeneous graph-based refinement, PIHG effectively captures propagation patterns and achieves accurate and generalizable multi-band radio map prediction across diverse wireless environments.}}

The main contributions of our work can be summarized as follows:
\begin{itemize}
    \rev{
  \item We investigate the integration of physical knowledge into data-driven learning for radio map prediction. \revtwo{We not only incorporate physical equations into the learning objective but also develop a graph-based architecture that models fine-grained spatial propagation relationships, thereby improving both prediction accuracy and generalization.} }
    
    \item \revtwo{We propose PIHG, a physics-inspired heterogeneous graph neural network for multi-band radio map prediction. PIHG follows a coarse-to-fine paradigm: it employs a physics-inspired coarse-grained estimation module to produce an initial radio map and a propagation-aware heterogeneous graph neural network to capture complex spatial propagation relationships for fine-grained radio map prediction.}

    \rev{\item We conduct extensive experiments on a large-scale multi-band radio map dataset under diverse environments and frequency bands. The proposed PIHG achieves state-of-the-art performance against all baselines across all four metrics, i.e., mean squared error (MSE), normalized mean squared error (NMSE), root mean squared error (RMSE), and peak signal-to-noise ratio (PSNR), with improvements of 13.49\%, 24.25\%, 6.42\%, and 4.2\% over the second-best baseline, respectively. These consistent gains across diverse scenarios and frequency bands confirm the effectiveness and robustness of PIHG for multi-band radio map prediction.   
    }
\end{itemize}

The remainder of this paper is organized as follows. Section~\ref{sec5} reviews related work. Section~\ref{sec2} introduces the preliminaries and problem formulation. Section~\ref{sec3} presents the proposed PIHG framework. Section~\ref{sec4} reports the experimental results, and Section~\ref{sec6} concludes the paper.
\section{Related Work} 
\label{sec5}

\subsection{Radio Map Prediction}
Traditional radio map prediction methods mainly include physical model-based and interpolation-based approaches. Physical model-based methods rely on predefined propagation or channel models~\cite{slam_jsc,8648450, model_Based_jsc,chen2024diffraction,wang2024sparse}, such as log-normal shadowing or log-distance path loss models~\cite{MBI}. In contrast, interpolation methods~\cite{IDW, kriging, Graphinterpolation}, such as inverse distance weighting (IDW)~\cite{IDW}, estimate unmeasured locations from sparse samples based on spatial correlation. Recent studies further combine physical assumptions with interpolation techniques~\cite{zhang2024radiomap,model_interpolation,UniRM,crowd_sourcing,tensor_completion}. However, model-based methods are sensitive to model selection and simplified assumptions, while interpolation-based methods tend to produce over-smoothed maps and struggle to capture complex propagation effects such as sharp shadowing and reflections.


Recently, data-driven methods have been widely adopted for radio map prediction because of their ability to model complex nonlinear propagation patterns. Representative approaches include CNN-based models such as RadioUNet~\cite{RadioUNet} and its variants~\cite{PMNet, PEFNet}, Transformer-based models such as Swin-UNet~\cite{swin_unet} and RadioFormer~\cite{RadioFormer}, and generative models based on GANs~\cite{RME-GAN, zhang2024fast} or diffusion models~\cite{RadioDiff, luo2024rm}. Although these methods provide efficient prediction and strong representation capabilities, they rely heavily on training data and model propagation effects only implicitly, limiting their generalization across environments and frequency bands.

\subsection{Graph Neural Networks}
\revtwo{Although CNNs are effective at processing structured grid data in computer vision, they are less suitable for modeling irregular, non-Euclidean relationships~\cite{7558228}}. Graph Neural Networks (GNNs)~\cite{bronstein2017geometric, wang2019dynamic} address this limitation by modeling graph-structured data through relational message passing. Representative architectures include GCNs~\cite{GCN,niepert2016learning}, which aggregates normalized neighbor features, and GATs~\cite{GAT}, which use attention to adaptively weight neighboring nodes. Recent studies have applied GNNs to radio map estimation, including GCN-based~\cite{zhang2024radio} and GAT-based methods~\cite{chen2023graph, li2024radiogat}. These methods model spatial relationships through graph structures. However, these methods mostly rely on homogeneous graphs that treat different entities and relations uniformly, ignoring the heterogeneity among transmitters, buildings, receiver grids, and propagation relations. This limits their ability to capture fine-grained propagation patterns for radio map prediction.

In this work, we propose a physics-inspired heterogeneous graph neural network for radio map prediction. \revtwo{The framework incorporates propagation-related physical knowledge into the initial estimation process and further leverages a propagation-aware heterogeneous graph to model environment-dependent spatial dependencies for refinement.} \revtwo{By combining physics-inspired estimation with graph-based modeling, the proposed method improves prediction accuracy and generalization.}
\begin{figure*}[tb]
    \centering
    \vspace{-2mm}
    \subfloat[]{\includegraphics[width=1.7in]{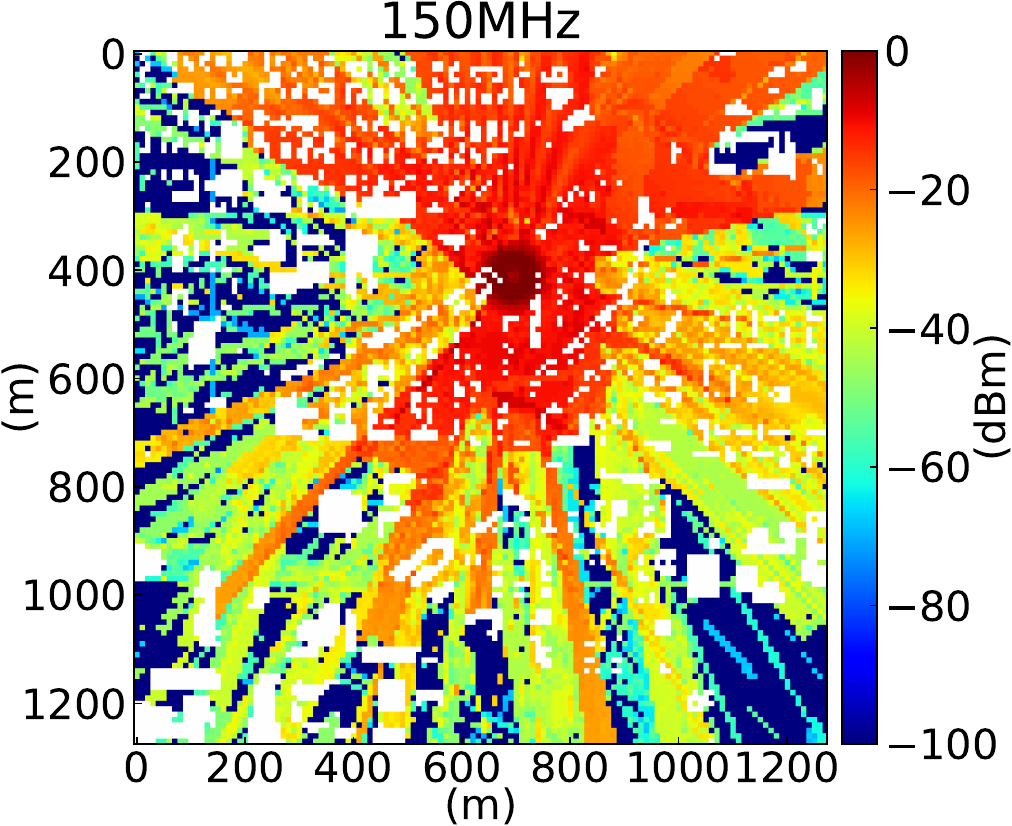}}\label{fig:a}\hfil
    \subfloat[]{\includegraphics[width=1.7in]{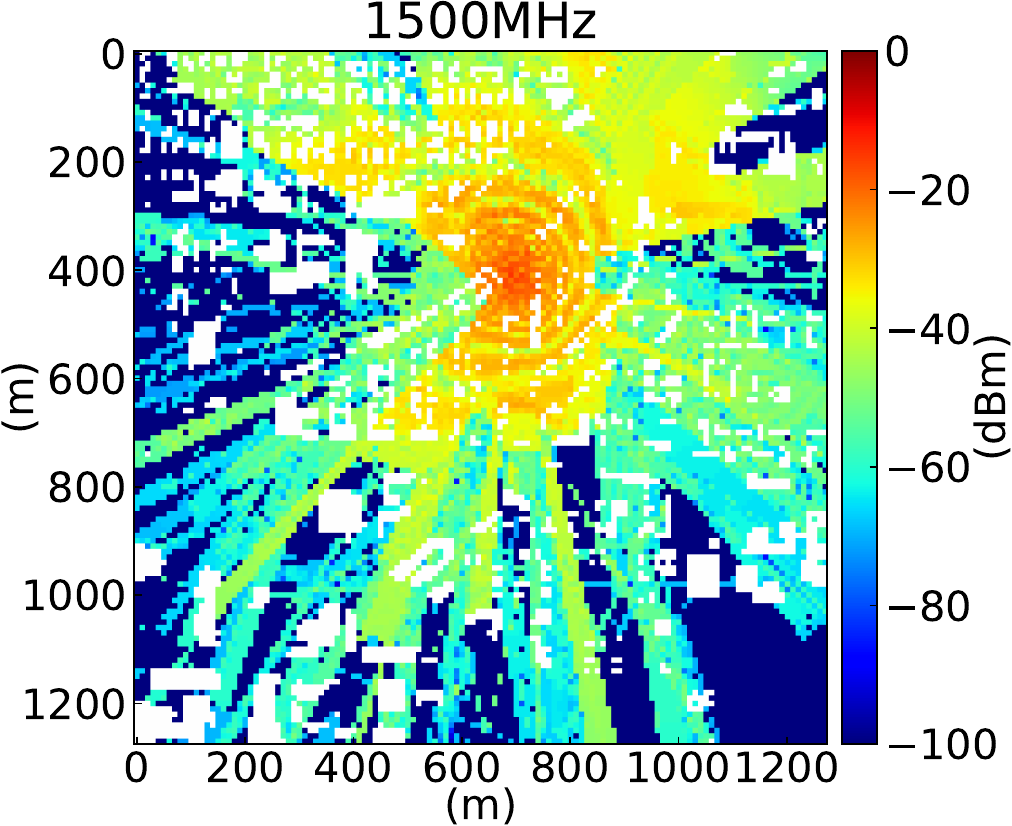}}\label{fig:b}\hfil
    \subfloat[]{\includegraphics[width=1.7in]{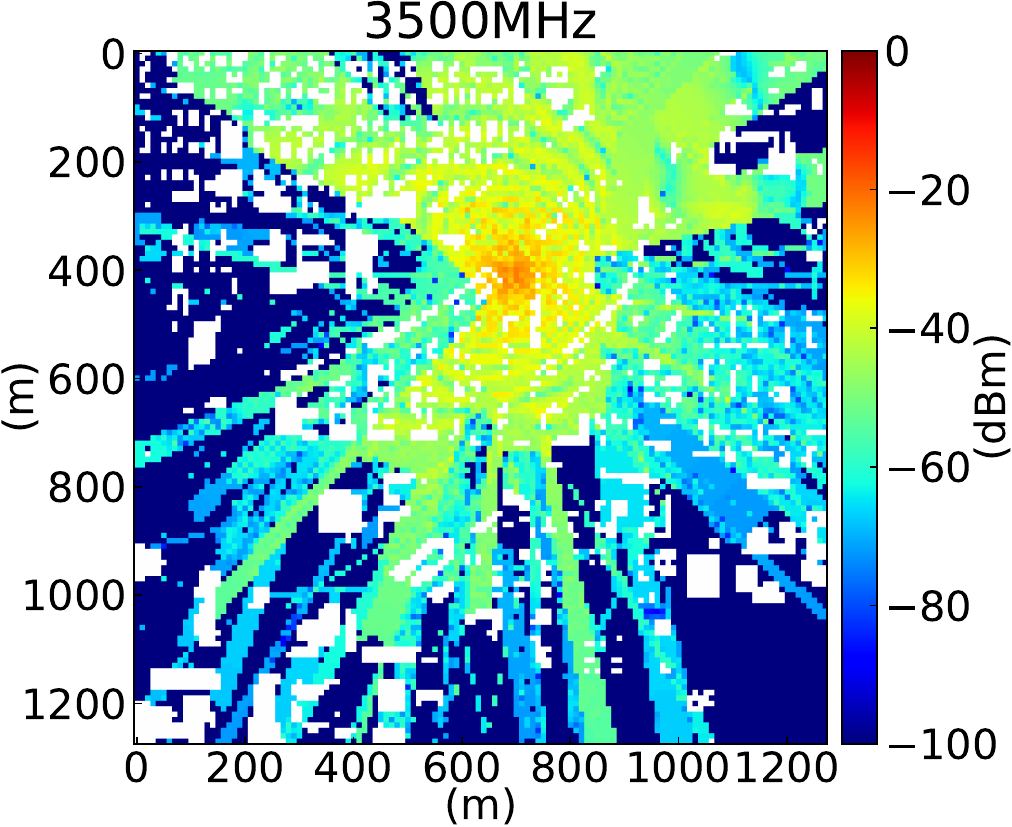}}\label{fig:c}\hfil
    \subfloat[]{\includegraphics[width=1.7in]{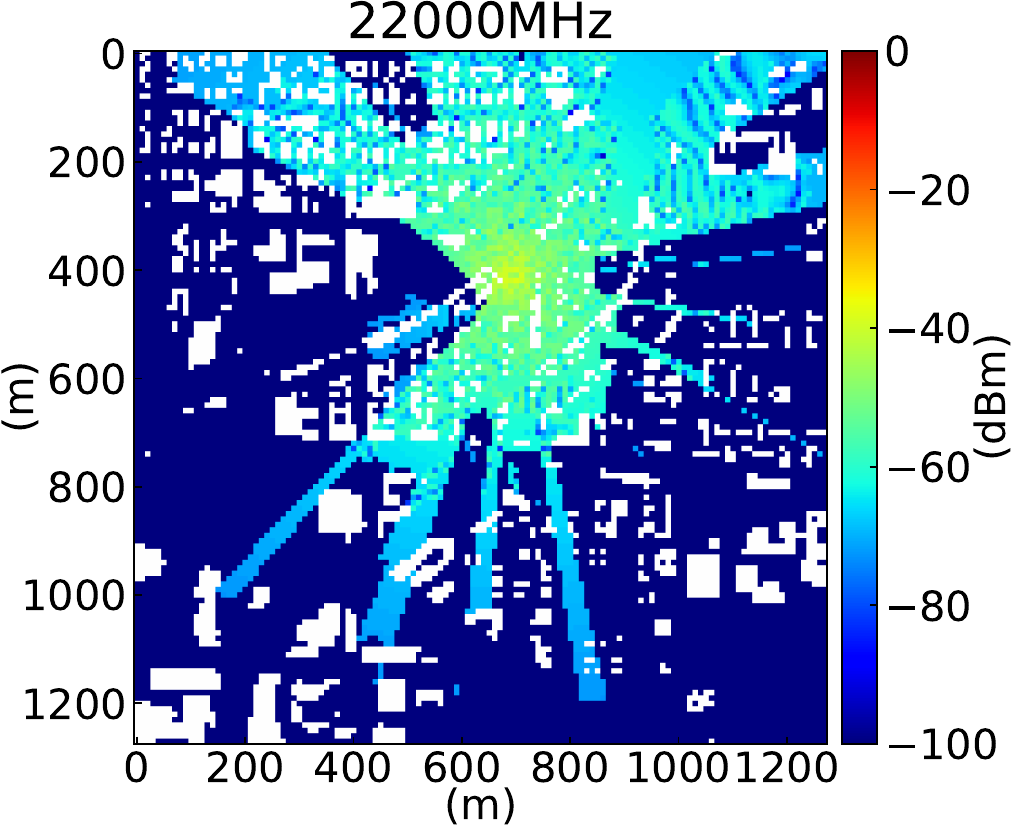}}\label{fig:d}
    \caption{SpectrumNet radio map examples at different frequency bands: (a) 150 MHz, (b) 1500 MHz, (c) 3500 MHz, and (d) 22000 MHz.}
    \vspace{-2mm}
    \label{fig: dataset example}
\end{figure*}

\section{Preliminaries} 
\label{sec2}

\subsection{Multi-band Radio Map}

Multi-band radio maps characterize the spatial distribution of received signal strength or path loss at different carrier frequencies. Figure~\ref{fig: dataset example} shows examples from the same region across multiple bands. Because of wavelength-dependent interactions with obstacles, different frequencies exhibit distinct propagation patterns. Lower-frequency signals, such as 150 MHz and 1500 MHz, exhibit stronger diffraction and penetration, resulting in wider coverage. In contrast, higher-frequency signals, such as 3500 MHz and 22000 MHz, undergo greater attenuation and blockage, producing more pronounced shadowing and sharper signal boundaries. These variations make it difficult to learn a unified model across bands.   An effective multi-band prediction framework should therefore capture both shared propagation characteristics and frequency-specific attenuation patterns to generalize across frequencies and environments.

\subsection{Physics-Based Modeling}
A radio map describes how the received signal power attenuates as an electromagnetic wave propagates through space. Radio propagation follows certain path models, such as the Friis Transmission Equation~\cite{Friis}. The free-space path loss model can be expressed as
\begin{equation}\label{eq_fspl}
P_{n,m}^{\mathrm{rx}} = P_{m}^{\mathrm{tx}} - L_c - \eta_f \log_{10}(f) - \eta_d \log_{10}(d_{n,m}),
\end{equation}
where $P_{m}^{t}$ and $P_{n,m}^{\mathrm{rx}}$ in dBm are the transmission power of the transmitter $m$ and the received power of the receiver $n$ from transmitter $m$, respectively. $f$ is the radio frequency in MHz. $\eta_f$ and $\eta_d$ are the frequency fading factor and the distance fading factor, respectively. $L_c$ is the constant propagation loss and $d_{n,m}$ is the distance between the receiver $n$ and transmitter $m$. In a multi-transmitter scenario, the received power at the receiver $n$ can be written as
\begin{equation}\label{eq_revp}
P_{n}^{\mathrm{rx}} = \sum_{m=1}^{M}P_{n,m}^{\mathrm{rx}},
\end{equation}
where $M$ is the number of transmitters. We will construct a spectral obstruction map based on radio propagation modeling, leveraging propagation characteristics to establish correlations among different spatial locations.

Since received power is proportional to the squared magnitude of the electric field, radio propagation can also be modeled via electromagnetic field theory. In a two-dimensional region $D$, the total electric field $E_\mathrm{tot}(\bm{p})$ at a point $\bm{p}$ is expressed by the Volume Integral Equation (VIE)~\cite{chew1999waves} as
\begin{equation}\label{eq_etot}
E_\mathrm{tot}(\bm{p}) = E_\mathrm{inc}(\bm{p}) + E_\mathrm{scat}(\bm{p}), \quad \bm{p} \in D,
\end{equation}
\begin{equation}\label{eq_einc}
E_\mathrm{inc}(\bm{p}) = G(\bm{p}_\mathrm{tx} - \bm{p}),
\end{equation}
\begin{equation}\label{eq_scat}
E_\mathrm{scat}(\bm{p}) = k^{2} \int_{D} G(\bm{p} - \bm{p}') \, \chi(\bm{p}') \, 
E_\mathrm{tot}(\bm{p}') \, d\bm{p}', \bm{p} \in D.
\end{equation}
$E_\mathrm{inc}$ is the incident electric field from the transmitter, $E_\mathrm{scat}$ is the scattered field, $G$ is the Green's function, and $\chi$ is the contrast ratio that quantifies the contrast in electromagnetic properties of the scatterers. The total electric field $E_\mathrm{tot}$ is the superposition of the incident electric field and the scattered electric field. However, computing $E_\mathrm{tot}$ in complex environments is challenging, since the scattered electric field depends on the unknown total electric field within the scattering region.


The Method of Moments is commonly adopted to discretize the
VIE~\cite{chen2018computational}. Specifically, the region $D$ is
discretized into $N$ uniform spatial grids, and the integral operator
is approximated by a weighted summation over all grid cells. By
representing the total electric field as a set of discrete unknowns
over the grids, Eqs.~\eqref{eq_etot} and \eqref{eq_scat} can be
expressed as
\begin{equation}\label{eq_mom}
(\mathbf{I}+\mathbf{G}\boldsymbol{\chi})
\mathbf{E}_{\mathrm{tot}}
=
\mathbf{E}_{\mathrm{inc}},
\end{equation}
where $\mathbf{E}_{\mathrm{tot}}$ and $\mathbf{E}_{\mathrm{inc}}$
denote the discretized total and incident electric fields,
respectively. The matrix $\mathbf{G}$ represents the interactions
between spatial grids through the Green's function, and
$\boldsymbol{\chi}$ is a diagonal matrix containing the electromagnetic
contrast of each grid~\cite{richmond1965scattering}.

\revtwo{The electromagnetic contrast at location $\mathbf{p}$ and
frequency $f$ is calculated as
\begin{equation}\label{eq_contrast}
\chi(\bm{p},f)
=
\varepsilon_r(\bm{p})-1
-{j}\frac{\sigma(\bm{p})}
{2\pi f\varepsilon_0},
\end{equation}
where $\chi(\mathbf{p},f)$ denotes the complex electromagnetic contrast,
$\varepsilon_r(\mathbf{p})$ and $\sigma(\mathbf{p})$ denote the relative
permittivity and electrical conductivity at $\mathbf{p}$, respectively,
$\omega=2\pi f$ is the angular frequency, $\varepsilon_0$ is the
free-space permittivity. The frequency
dependence of the VIE is captured through the wavenumber-dependent
incident field and Green-function operator.}
\revtwo{The two-dimensional free-space Green's function is expressed as
\begin{equation}\label{eq_green}
G(\bm{p}-\bm{p}')
=
-\frac{{j}}{4}
H_0^{(2)}
\left(k\left\|\bm{p}-\bm{p}'\right\|_2\right),
\end{equation}
where $H_0^{(2)}(\cdot)$ is the zeroth-order Hankel function of the
second kind and $k=2\pi f\sqrt{\mu_0\varepsilon_0}$ is the free-space
wavenumber. The use of the free-space Green's function imposes the
outgoing-wave radiation condition without introducing an artificial
reflective boundary. The computational region is discretized into
$N$ uniform cells. Each cell has
dimensions $\Delta x\times\Delta y$ and area
$A=\Delta x\Delta y$. The
Green-function coefficients are obtained by integrating the kernel
over each grid cell, and the singular self-interaction term is
evaluated analytically using an equal-area circular-cell approximation
with radius $a=\sqrt{\Delta x\Delta y/\pi}$.}

\subsection{Problem Formulation}
This work aims to accurately predict multi-band radio maps by modeling the underlying radio propagation phenomena. For a given region of interest of size $H \times W$ with $M$ transmitters, the environment is represented by a building matrix $\mathbf{B} \in \mathbb{R}^{H \times W}$, where $B(x_i, y_i) = 1$ indicates the presence of a building at location $(x_i, y_i)$, and $B(x_i, y_i) = 0$ otherwise. Given the transmitter positions $\mathbf{P}_\mathrm{tx}$ and the building matrix $\mathbf{B}$, the objective is to design a model $\mathcal{D}$ with learnable parameters $\theta$ to predict the fine-resolution radio map across various transmission frequencies. The model is trained by minimizing the difference between the predicted radio map $\hat{\mathbf{P}_f}$ and the ground truth $\mathbf{P}_f$. The multi-band radio map prediction problem can be formulated as
\begin{equation}
\label{eq_obj}
\begin{aligned}
&\min_{\theta} \quad \mathcal{L}(\hat{\mathbf{P}}_f, \mathbf{P}_f) , \\
&\text{s.t.} \quad \hat{\mathbf{P}}_f = \mathcal{D}_{\theta}(\mathbf{B},\mathbf{P}_\mathrm{tx},f,\mathbf{P}_\mathrm{rx},;\theta),
\end{aligned}
\end{equation}
where $\mathbf{B}$ denotes the building layout, $\mathbf{P}_\mathrm{tx}$ represents transmitter positions, $f$ is the transmission frequency, and $\mathbf{P}_\mathrm{rx}$ indicates receiver positions.

\begin{figure*}[t]
  \centering
  \includegraphics[width=16cm]{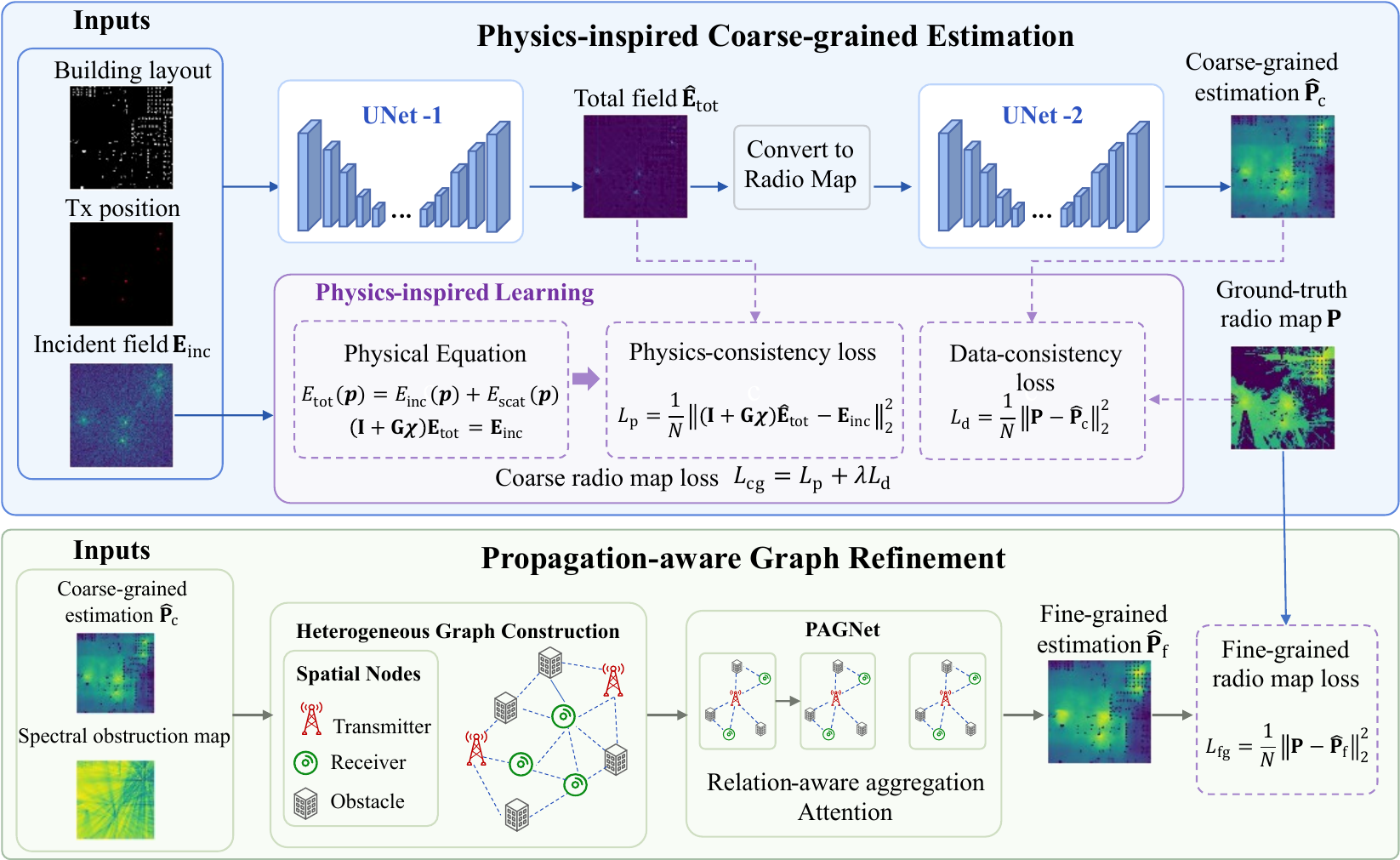}
  \caption{\revtwo{An illustration of the PIHG.}}
  \label{fig:framework}
\end{figure*}

\section{Methodology} 
\label{sec3}
\rev{
In this section, we will elaborate on our proposed framework in detail. First, we will present an overview of the framework architecture. Second, we will describe the coarse-grained radio map estimation module, which incorporates physical equations to estimate coarse-grained radio maps. After that, we will introduce the fine-grained radio map modification module, which refines the coarse-grained estimate using a heterogeneous graph neural network. Finally, we will analyze the computational complexity.}

\subsection{Framework Overview}
\rev{This subsection provides an overview of the proposed framework for accurate radio map prediction in complex environments. As illustrated in Figure~\ref{fig:framework}, the framework first incorporates physical knowledge into the learning process through the incident electric field and the VIE-based physics-consistency constraint, producing a coarse radio map that captures the global attenuation pattern. Based on this initial estimate, a propagation-aware heterogeneous graph neural network is introduced to model the relationships among transmitters, receivers, and obstacles, as well as their propagation-dependent correlations. Through this process, the framework refines the coarse estimate and produces a fine-grained radio map with improved prediction accuracy.

\textbf{Coarse-grained Estimation}. This module leverages physics-inspired formulations to generate a coarse radio map, providing an initial estimate that captures the global propagation characteristics.

\textbf{Fine-grained Modification}. This module refines the coarse-grained radio map using a propagation-aware heterogeneous graph neural network. By modeling relationships among environmental entities and propagation-related features, it improves the prediction and outputs a fine-grained radio map.

}

\rev{\subsection{Coarse-grained Estimation}
The coarse-grained estimation module aims to obtain an initial radio map by combining electromagnetic propagation constraints with supervised data fitting. \revtwo{Specifically, we incorporate the VIE into the learning process as a physics-consistency constraint, encouraging the estimated electric field to be consistent with t physical laws.} The incident electric field is first computed from the transmitter configuration using a Green's-function-based formulation. Then, a UNet-shaped network estimates the total electric field under the VIE constraint, and the field magnitude is converted into a preliminary radio map according to its physical relationship with received power. Finally, supervised learning is used to align the estimated radio map with the ground truth, producing the coarse-grained radio map.

The input features of this module include the transmitter position, the building layout, and the incident electric field.
\begin{itemize}
\item \textbf{Transmitter position}: The transmitter information is encoded by a binary matrix $\mathbf{P}_\mathrm{tx} \in \mathbb{R}^{H\times W}$ where $P_\mathrm{tx}(x_i,y_i) = 1$ indicates transmitter presence at coordinate $(x_i, y_j)$, and $0$ otherwise.

\item \textbf{Building layout}: The building layout is represented by a binary matrix $\mathbf{B} \in \mathbb{R}^{H\times W}$ where $B(x_i,y_j) = 1$ indicates building presence at $(x_i, y_j)$ and $0$ otherwise.

\item \textbf{Incident electric field}: The incident electric field $\mathbf{E}_\mathrm{inc} \in \mathbb{C}^{H\times W}$ is computed from Eq.~\eqref{eq_einc}. Since $\mathbf{E}_\mathrm{inc}$ are complex values with modulus as amplitude and angle as phase, we decompose $\mathbf{E}_\mathrm{inc}$ into real and imaginary components:
\begin{equation}\label{eq_eincat}
    \hat{\mathbf{E}}_\mathrm{inc}= \begin{bmatrix}
                \Re(\mathbf{E}_\mathrm{inc} ) ; \Im(\mathbf{E}_\mathrm{inc} )
            \end{bmatrix}.
\end{equation}
\end{itemize}
These four feature channels form the complete input tensor, incorporating both environmental structure and physical knowledge.

\revtwo{The coarse-grained estimation module comprises a cascade of two
UNets, referred to as UNet-1 and UNet-2. UNet-1 performs
VIE-constrained total-field estimation, whereas UNet-2 provides a
data-driven correction to the preliminary field-derived radio map.
Both networks follow an encoder--decoder architecture~\cite{UNet} with
skip connections and residual convolutional blocks using Group
Normalization and SiLU activation~\cite{SiLU}. Specifically, UNet-1
takes a four-channel input consisting of the building layout,
transmitter-position map, and the real and imaginary components of the
incident electric field. It outputs two channels representing the real
and imaginary components of the estimated total electric field. The
estimated field magnitude is then converted into a preliminary
single-channel radio map and passed to UNet-2. UNet-2 produces the
coarse-grained radio map by correcting discrepancies that cannot be
fully captured by the simplified physical model.}
\revtwo{The VIE constraint on UNet-1 is imposed through the following
physics-consistency loss:}
\begin{equation}\label{eq_klg}
\revtwo{
\mathcal{L}_\mathrm{p} =\frac{1}{N}\left\| (\mathbf{I} + \mathbf{G}\boldsymbol{\chi}) \hat{\mathbf{E}}_{\mathrm{tot}} -\mathbf{E}_{\mathrm{inc}} \right\|_2^2.}
\end{equation}
\revtwo{The Green-function operator is discretized
on the same $H\times W$ regular grid as the corresponding radio map,
with grid spacings $\Delta x$ and $\Delta y$ determined by its spatial
resolution. The electromagnetic contrast $\boldsymbol{\chi}$ is
calculated according to Eq.~\eqref{eq_contrast}. We assign a relative
permittivity of $4$ to building grids and $1$ to free-space grids,
while setting the conductivity to zero for both media. On the regular grid, the Green-function kernel depends only on the
relative displacement between grid cells. Therefore, the term
$\mathbf{G}\boldsymbol{\chi}\hat{\mathbf{E}}_{\mathrm{tot}}$ can be
evaluated as a two-dimensional discrete convolution using zero-padded
two-dimensional FFTs.}
Minimizing this residual encourages the estimated total electric field $\hat{\mathbf{E}}_{\mathrm{tot}}$ to satisfy the physical relationship described by the VIE. The estimated field magnitude is then converted into a preliminary radio map according to its relationship with received power. Since the simplified physical model may deviate from real observations, a second UNet learns a data-driven correction and produces the coarse-grained radio map. The data-consistency loss is defined as
\begin{equation}\label{eq_dat}
\revtwo{
\mathcal{L}_\mathrm{d} = \frac{1}{N}\left\| \mathbf{P}-\hat{\mathbf{P}}_\mathrm{c} \right\|_2^2,}
\end{equation} 
where $\mathbf{P}$ denotes the ground-truth radio map, and $\hat{\mathbf{P}}_\mathrm{c}$ represents the estimated coarse-grained radio map. Therefore, the training objective of the coarse-grained radio map estimation module is defined as

\begin{equation}\label{eq_cg}
\revtwo{
\mathcal{L}_\mathrm{cg} = \mathcal{L}_\mathrm{p} + \lambda\mathcal{L}_\mathrm{d},}
\end{equation} 
where $\lambda$ balances the data consistency loss and the physics-consistency loss. The estimated coarse-grained radio map is then used as input to the fine-grained radio map prediction module, serving as the initial node features for heterogeneous graph learning.
}

\rev{\subsection{Fine-grained Modification}}
\rev{We introduce a graph neural network to further modify the coarse radio map estimation. We formulate fine-grained radio map refinement as a graph learning task, where spatial grids are treated as nodes and propagation-induced relationships are modeled as edges. The proposed heterogeneous graph jointly considers spatial proximity and propagation condition similarity characterized by the Spectral Obstruction Map (SOM). On this basis, we introduce the Propagation-aware Heterogeneous Graph Neural Network (PAGNet), which learns relation-specific attention and aggregates information across different node and edge types to refine the radio map prediction.}


\subsubsection{Propagation Environment Graph Construction}
\rev{To enable fine-grained modeling of spatial propagation relationships, we construct a physical propagation structured heterogeneous graph that encodes both structural and spectral characteristics of the wireless environment. This graph serves as the core representation for learning non-Euclidean dependencies induced by environmental attenuation. }The construction process integrates physical principles into three key components: spectral obstruction modeling, physics-aware edge construction, and heterogeneous graph modeling.

\begin{figure}[tb]
    \centering
    \vspace{-2mm}
    \includegraphics[width=0.8\linewidth]{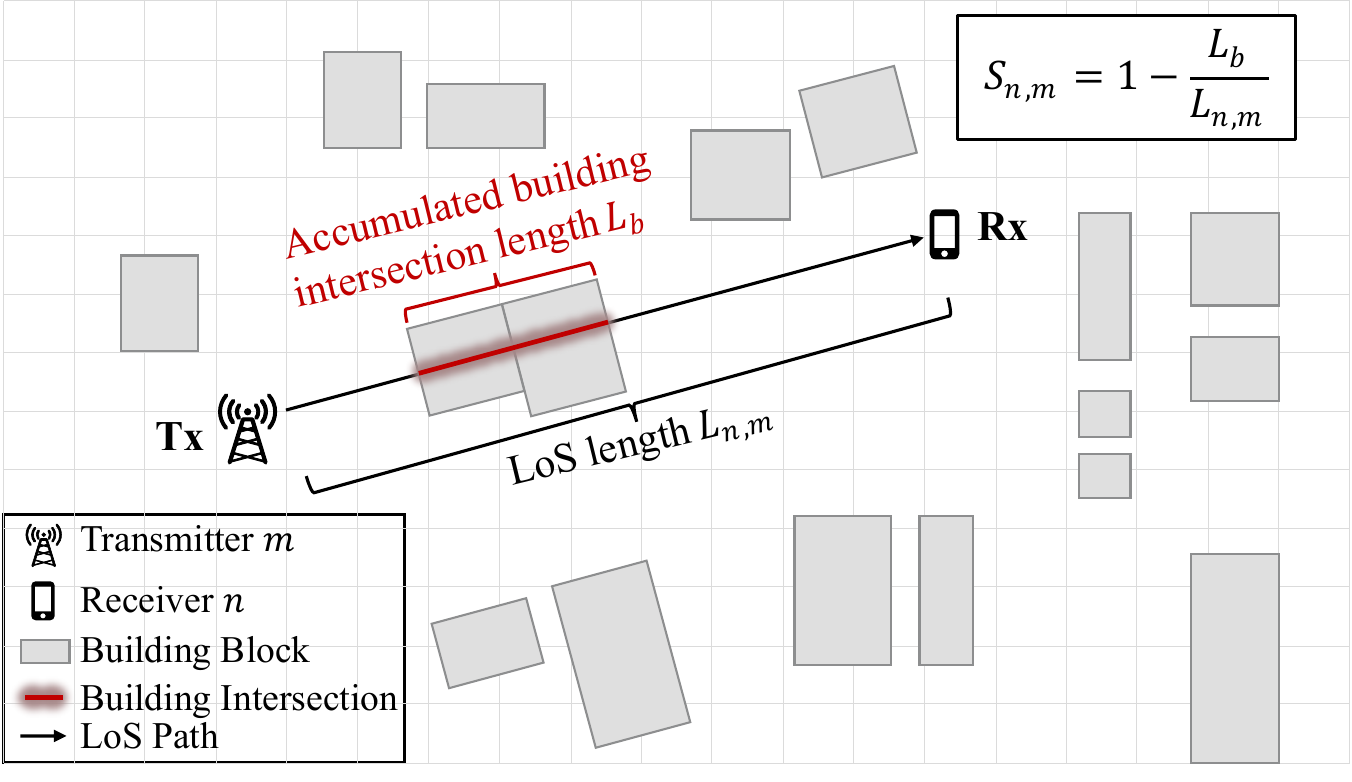}
    \vspace{-2mm}
    \caption{\rev{Illustration of the Spectral Obstruction Map (SOM) construction.}}
    \label{fig: som}
    \vspace{-2mm}
\end{figure}

\textbf{Spectral Obstruction Modeling}.
We first compute a spectral obstruction map (SOM) to characterize
frequency-dependent attenuation caused by environmental obstacles.
\revtwo{Following the radio-depth-based path characterization adopted
in prior studies~\cite{zhang2024radiomap,li2024radiogat}, we define an
\emph{obstacle factor} $S_{n,m}\in[0,1]$ as the non-building fraction
along the line-of-sight (LOS) path between transmitter $m$ and receiver
$n$.}
As shown in Fig.~\ref{fig: som}, it is calculated as
\begin{equation}
S_{n,m}=1-\frac{L_b}{L_{n,m}},
\end{equation}
where $L_{n,m}$ is the total length of the LOS path, and $L_b$ is the
accumulated length of the path segments intersecting building regions.
The obstacle-aware received power at grid $n$ from transmitter $m$ is
modeled as
\begin{equation}\label{eq_espl}
\hat{P}_{n,m}^{\mathrm{rx}}
=
S_{n,m}\!\left(
P_m^{\mathrm{tx}}
-L_c
-\eta_f\log_{10}(f)
-\eta_d\log_{10}(d_{n,m})
\right),
\end{equation}
\revtwo{where $\hat{P}_{n,m}^{\mathrm{rx}}$ denotes obstacle-aware received power. Since distance-dependent attenuation varies relatively slowly
within local neighborhoods, we use the frequency-dependent obstruction
term to construct the SOM:}
\begin{equation}\label{eq_monm}
O_n(f)=\sum_{m=1}^{M}S_{n,m}\eta_f\log_{10}(f).
\end{equation}
Here, $O_n(f)$ aggregates the frequency-dependent obstruction
contributions from all transmitters at grid $n$.

\textbf{Propagation-aware Edge Construction}.
Edges represent relational connections between nodes, typically indicating interactions or mutual influence. \revtwo{Inspired by the radio-depth-based connectivity criterion in
RadioGAT~\cite{li2024radiogat}, we determine candidate edges by jointly
considering SOM similarity and spatial proximity, thereby connecting
nearby nodes with similar propagation conditions.}
An edge between nodes $i$ and $j$ is established as
\begin{equation}\label{eq_edge}
E(i,j)=
\begin{cases}
1, & |O_i(f)-O_j(f)|\leq\tau_o
     \ \text{and}\
     \|\bm{p}_i-\bm{p}_j\|_2\leq\tau_d,\\
0, & \text{otherwise},
\end{cases}
\end{equation}
where $\bm{p}_i$ and $\bm{p}_j$ denote the spatial coordinates of nodes
$i$ and $j$, respectively, and $\tau_o$ and $\tau_d$ are the obstruction
difference and spatial distance thresholds.
\revtwo{The resulting connections are subsequently organized into a
heterogeneous graph according to the distinct electromagnetic roles
and relations of transmitters, receivers, and obstacles.}


\textbf{Heterogeneous Graph Modeling}.
While the edge structure models spatial-spectral dependencies, the wireless environment itself involves multiple entity types, including transmitters, receivers, and buildings, with distinct physical behaviors. To capture this diversity, we introduce a heterogeneous graph $\mathcal{G}=(\mathcal{V},\mathcal{E})$ containing multiple node and relation types. Specifically, we define three distinct node types based on their electromagnetic roles: \textit{transmitter nodes} as wave sources, \textit{obstacle nodes} as scatterers and blockers, and \textit{receiver nodes} as building-free grids that record received power. \revtwo{Each grid labeled as a building is represented as an individual obstacle node at its original spatial location. } This heterogeneous representation preserves the distinct propagation roles of these spatial entities, providing a physically meaningful basis for modeling their type-specific interactions.


\rev{Edges between heterogeneous node types are established according to Eq.~\eqref{eq_edge}, capturing relationships among entities in the propagation environment. Specifically, edges between receiver nodes capture spatial correlations among nearby locations with similar propagation conditions. Edges between transmitter and receiver nodes provide transmitter-conditioned context by associating a receiver with its relevant signal source. Edges between building and receiver nodes introduce environment-dependent context, allowing the model to account for local geometric effects. This heterogeneous structure enables relation-specific message passing, where different edge types contribute differently during learning. Consequently, the constructed graph encodes both geometric structure and propagation-related patterns, enabling the network to learn complex non-Euclidean dependencies in radio propagation.}

We uniformly partition the target region into $N$ grids, each of which is divided into $B$ blocks, to obtain tractable graph sizes. For each block containing $P=N/B$ grids, a local graph $\mathcal{G}_b=(\mathcal{V}_b,\mathcal{E}_b)$ is constructed using spatial propagation parameters, allowing fine-grained modeling of local propagation interactions. \rev{The local graph $\mathcal{G}_b$ follows the same heterogeneous graph construction rules as the global graph formulation, with the node set restricted to the spatial block $b$. The proposed heterogeneous graph neural network operates on these block-wise local graphs, and the final prediction for the entire region is obtained through block-wise aggregation.}

\subsubsection{Propagation-aware Heterogeneous Graph Neural Network (PAGNet)}
\begin{figure}[t]
  \centering
  \includegraphics[width=1\linewidth]{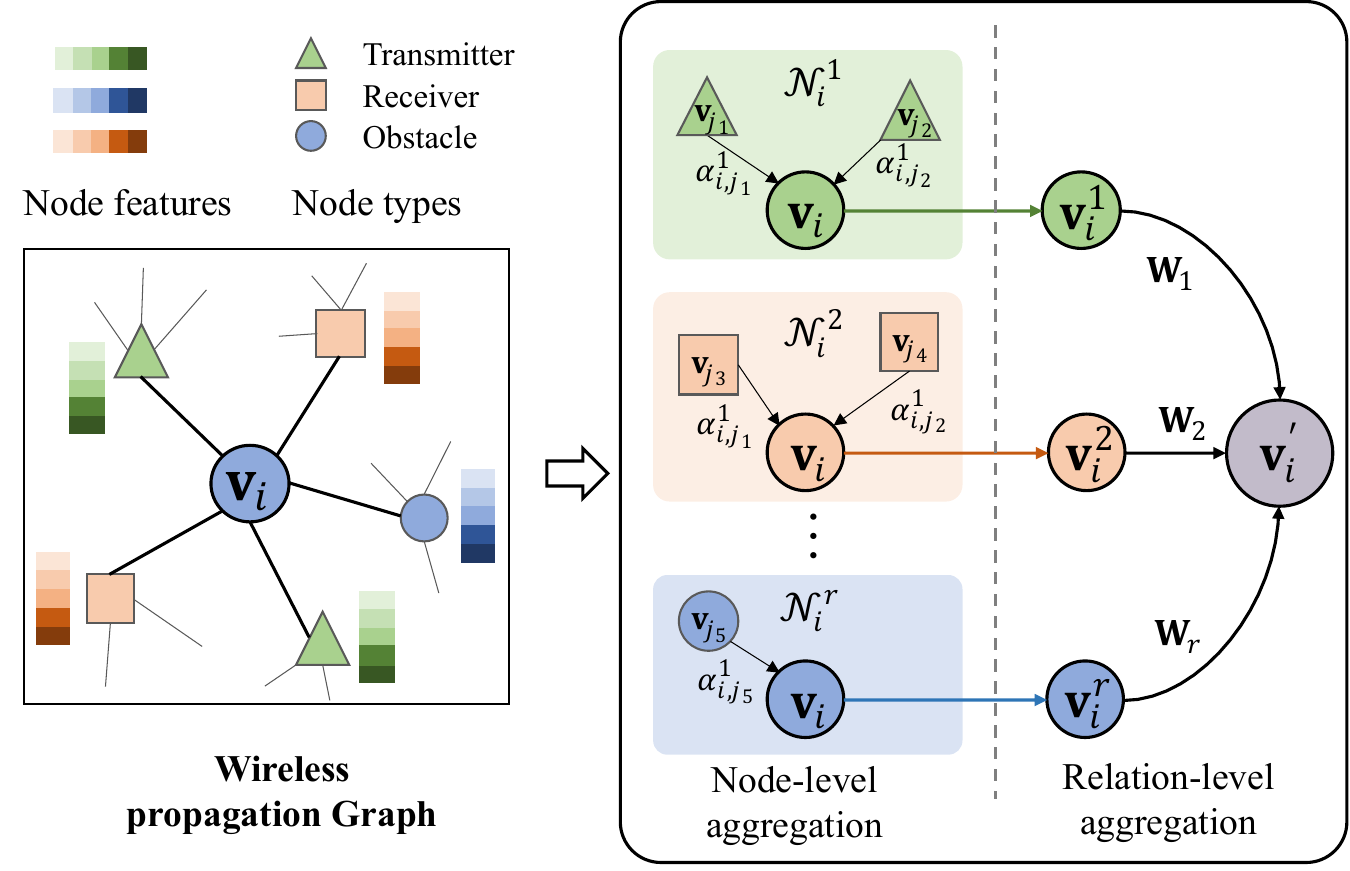}
    \caption{\revtwo{Illustration of the propagation-aware graph aggregation
    process in PAGNet. Here, $\alpha_{ij}^{r}$ is the attention coefficient
    between nodes $i$ and $j$ under relation $r$, and $\mathcal{N}_i^{r}$
    is the set of neighbors of node $i$ under relation $r$. Moreover,
    $\mathbf{W}_{r}$ denotes the relation-specific weight matrix, and
    $\mathbf{v}_{i}'$ represents the updated representation of node $i$.}}
  \label{fig:hrgat}
\end{figure}

We propose PAGNet, a propagation-aware graph neural network designed to learn relation-specific attention weights and adaptively aggregate information across heterogeneous nodes and edges. Figure~\ref{fig:hrgat} illustrates the propagation-aware graph aggregation process in PAGNet. As illustrated in Fig.~\ref{fig:hrgat}, PAGNet performs propagation-aware graph aggregation through both node-level and relation-level processing. By enabling relation-specific message passing and attention mechanisms, PAGNet effectively captures non-Euclidean spatial correlations that stem from various propagation phenomena.

\textbf{Model inputs.}
\rev{The inputs to the propagation-aware heterogeneous graph neural
network consist of node features and the graph structure. Each node
feature concatenates the coarse-grained received signal strength with a
learnable node-type embedding, enabling the network to distinguish different electromagnetic roles during message passing. 
The received signal strength is obtained
from the coarse-grained estimation module and assigned to each node
according to its spatial location. To encode node heterogeneity, type
identifiers 0, 1, and 2 represent receiver, obstacle, and transmitter
nodes, respectively, and are mapped to low-dimensional embeddings through
a learnable embedding layer. The graph structure specifies node
connectivity and relation types. Typed edges represent different relations
and are constructed based on spatial proximity and similarity in
propagation conditions. As a result, the graph structure varies across
environments. Node-type embeddings and relation-aware attention jointly enable PAGNet to model heterogeneous interactions in complex propagation environments.}

\textbf{Relation-aware aggregation.}
\rev{PAGNet operates on graph-structured data, where nodes and edges represent environment-dependent spatial and propagation relationships. For different environments, the resulting graph topologies may vary due to differences in transmitter locations and building layouts. PAGNet learns to model the relationships among nodes through relation-aware message passing on the graph.}
Give $p$ node features $\mathbf{V}^{(l)}=\{\mathbf{v}_i^{(l)}\}_{i=1}^{p}$ and relation set $\mathcal{R}$, each relation $r\in \mathcal{R}$ has its own relation-specific weight matrix $\mathbf{W}_r$ and relation-specific attention vector $\mathbf{a}_r$. For node $i$ and relation type $r$, the PAGNet computes the attention coefficient $\alpha_{ij}^{r}$ between node $i$ and its neighbor $j$ under relation $r$ follows
\begin{equation}\label{eq_alpha}
\alpha_{ij}^r = \frac{\exp \left( \text{LeakyReLU} \left( \mathbf{a}_r^\top [\mathbf{W}_r \mathbf{v}_i^{(l)} \parallel \mathbf{W}_r \mathbf{v}_j^{(l)}] \right) \right)}{\sum_{k \in \mathcal{N}_i^r} \exp \left( \text{LeakyReLU} \left( \mathbf{a}_r^\top [\mathbf{W}_r \mathbf{v}_i^{(l)} \parallel \mathbf{W}_r \mathbf{v}_k^{(l)}] \right) \right)},
\end{equation}
where $\mathbf{v}_i^{(l)}$ and $\mathbf{v}_j^{(l)}$ denote the input feature of nodes $i$ and $j$ at the $l$-th layer of PAGNet, $\mathcal{N}_{i}^{r}$ represents the set of neighbors of node $i$ under relation layer $r$, and $ \parallel $ denotes concatenation.  The updated node feature is obtained by aggregating messages from all relations
\begin{equation}
\mathbf{v}_{i}^{(l+1)} = \sigma \left( \sum_{r \in \mathcal{R}} \sum_{j \in \mathcal{N}_i^r} \alpha_{ij}^r \cdot \mathbf{W}_r \mathbf{v}_j^{(l)} \right),
\label{eq:rgat_update}
\end{equation}
where $\sigma$ is the nonlinear activation. Two PAGNet layers with residual connections are stacked to enhance feature expressiveness and stabilize the training process.

\revtwo{PAGNet refines the radio map in a block-wise manner. The outputs from all blocks of a region are combined to produce a complete fine-grained radio map $\hat{\mathbf{P}}_{\mathrm{f}}$. Supervised learning minimizes the discrepancy between the predicted radio map $\hat{\mathbf{P}}_{\mathrm{f}}$ and the ground truth $\mathbf{P}$:
\begin{equation}\label{eq_datloss}
    \mathcal{L}_\mathrm{fg}= \frac{1}{N} \|\mathbf{P} - \hat{\mathbf{P}}_{\mathrm{f}} \|_2^2.
\end{equation}
}

\rev{
\subsection{Computational Complexity Analysis}
We analyze the computational complexity of PIHG from both graph construction and model inference perspectives.

\textbf{Graph Construction Complexity.} For a region of size $H \times W$, the propagation graph is constructed based on the spectral obstruction map (SOM) and spatial proximity. Let $L$ denote the number of sampling points along each transmitter--grid path, typically $L = \Theta(\max\{H, W\})$, and let $k$ denote the number of neighboring nodes, which is a small constant under local construction. The complexity consists of two parts: SOM computation with complexity $\mathcal{O}(H \cdot W \cdot L)$ and graph construction with complexity $\mathcal{O}(H \cdot W \cdot k)$. The overall graph construction complexity is
\begin{equation}
\mathcal{O}(H \cdot W \cdot L + H \cdot W \cdot k).
\end{equation}
Although this preprocessing introduces additional cost compared to purely convolutional models, it is performed once per environment and remains computationally manageable. After graph construction, PIHG only involves forward propagation of the neural networks, ensuring efficient prediction.

\textbf{Inference Cost.}
The inference process consists of a forward pass of the UNet and block-wise graph neural network computation. The UNet is executed once per region, while the graph neural network is applied to $P$ local blocks. Denoting the computational cost of the GNN on a single block as $F$, the total GNN complexity is $\mathcal{O}(P \cdot F)$. This block-wise design restricts graph computation to local neighborhoods, avoiding the high computational cost of global graph operations and enabling efficient scaling to large spatial regions.
}

\section{Experiments} 
\label{sec4}

In this section, we evaluate the proposed PIHG framework. We first describe the experimental setup, including datasets, baselines, and evaluation metrics. Then, we assess the model from multiple perspectives, including overall accuracy, multi-band and multi-scenario performance, robustness, ablation studies, computational efficiency, and qualitative visualization. The results demonstrate the effectiveness and generalization capability of the proposed approach.

\subsection{Dataset Description}
We evaluate the proposed method on the public multi-band radio map dataset SpectrumNet~\cite{SpectrumNet}. The dataset contains 15,300 building maps, covering 11 diverse terrain scenarios. Each region spans $1.28$ km $\times$ $1.28$ km with a spatial resolution of 10 m, resulting in $128 \times 128$ grids. Radio maps are provided at three heights i.e., 1.5 m, 30 m, and 200 m, and we use the ground-level data at 1.5 m. A distinctive feature of this dataset is its comprehensive multi-band coverage, providing multi-band measurements across five carrier frequencies from 150 MHz to 22 GHz. The received power is normalized to $[0,1]$, where -120 dBm and 60 dBm correspond to 0 and 1, respectively. The dataset statistics are summarized in Table~\ref{tab:dataset}. \rev{For each task, the dataset is divided into training, validation, and testing sets with a ratio of 7:1:2. The partition is performed at the geographical region level, where each region corresponds to a distinct environment characterized by its building layout. All radio maps associated with the same geographical region are assigned to a single subset, ensuring that no environment appears simultaneously in the training, validation, or testing sets. }

\renewcommand{\arraystretch}{1.2}
\begin{table}[t]
\begin{center}
    \caption{Properties of the SpectrumNet Dataset.} \label{tab:dataset}
    \vspace{-2mm}
    \begin{tabular}{c|c}
    \toprule
    \textbf{Properties} & \textbf{SpectrumNet} \\
    \hline
    \textbf{Real world maps} & {15,300}\\
    \hline
    \textbf{Map size} & {128 $\times$ 128} \\
    \hline
    \textbf{Spatial resolution} & {10 m} \\
    \hline
    \multirow{2}{*}{\textbf{Scenario types}} & {dense urban, ordinary urban, rural, suburban, forest,} \\
    & {mountainous, desert, grassland, island, ocean, lake}\\
    \hline
    \textbf{Sample heights} & {1.5 m, 30m, 200m} \\
    \hline
    \textbf{Frequencies} & {150 MHz, 1.5 GHz, 1.7 GHz, 3.5 GHz, 22 GHz} \\
    \bottomrule
    \end{tabular}
\end{center}
\vspace{-2mm}
\end{table}

\subsection{Baselines and Metrics}

\subsubsection{Baselines}
To thoroughly evaluate the proposed model, we compare it against several state-of-the-art methods in radio map estimation. The selected baselines are listed below.
\begin{itemize}
   \item \textbf{RadioUNet}~\cite{RadioUNet}. RadioUNet uses a convolutional
U-Net to model the spatial relationship between environmental layouts and
signal attenuation.

    \item \textbf{AE}~\cite{AE}. AE Uses a deep completion autoencoder to exploit radio map structures.

\item \textbf{PMNet}~\cite{PMNet}. PMNet employs atrous convolutions to
capture multiscale contextual information for radio map prediction.

    \item \textbf{UNetDCN}~\cite{UNetDCN}. UNetDCN is a U-Net with deformable convolutions to handle scale variations and capture broader context in urban map data.

    \item \textbf{RadioFormer}~\cite{RadioFormer}. RadioFormer is a transformer-based model for estimating radio maps. 

    \item \textbf{RadioDiff}~\cite{RadioDiff}. RadioDiff is a diffusion-based generative model for predicting radio maps. 

    \item \textbf{PEFNet}~\cite{PEFNet}. PEFNet integrates electromagnetic
    field equations into a physics-informed neural network for radio map
    estimation.
    \item \textbf{PhyRMDM}~\cite{PhyRMDM}. PhyRMDM is a physics-aligned
    diffusion model that incorporates physical principles into learned
    representations.
    
\end{itemize}

\revtwo{
\subsection{Metrics}
We employ four metrics to evaluate radio map prediction: mean squared
error (MSE), root mean squared error (RMSE), normalized mean squared
error (NMSE), and peak signal-to-noise ratio (PSNR). All ground-truth
and predicted radio maps are represented on the normalized $[0,1]$
scale, and the predictions are clipped to this range before evaluation. Each metric is computed separately for each test radio map, and the reported result is the arithmetic mean of the corresponding per-map values over the entire test set. For each test radio map, the MSE is calculated as
\begin{equation}
\mathrm{MSE}
=
\frac{1}{N}
\sum_{i=1}^{N}
\left(y_i-\hat{y}_i\right)^2,
\end{equation}
where $N$ is the number of spatial grids, and $y_i$ and $\hat{y}_i$
denote the ground-truth and predicted values at grid $i$, respectively.
The RMSE is defined as
\begin{equation}
\mathrm{RMSE}
=
\sqrt{
\frac{1}{N}
\sum_{i=1}^{N}
\left(y_i-\hat{y}_i\right)^2
}.
\end{equation}
The NMSE is calculated as
\begin{equation}
\mathrm{NMSE}
=
\frac{
\sum_{i=1}^{N}
\left(y_i-\hat{y}_i\right)^2
}{
\sum_{i=1}^{N}y_i^2
}.
\end{equation}
The PSNR is defined as
\begin{equation}
\mathrm{PSNR}
=
10\log_{10}
\left(
\frac{r^2}{\mathrm{MSE}}
\right),
\end{equation}
where $r=1$ is the maximal possible value in the radio map.
}

\subsection{Implementations}
In all experiments, PIHG and all baseline methods are trained using the same inputs, namely the building layout and transmitter locations. \revtwo{For graph construction, the frequency fading factor is set to $\eta_f=20$, consistent with the coefficient of the logarithmic frequency term in the standard free-space path loss (FSPL) model. The obstruction difference threshold $\tau_o$ and the spatial distance threshold $\tau_d$ are empirically set to 3.5 and 45~m, respectively, to balance propagation-condition similarity and local graph connectivity.} \revtwo{For the coarse-grained learning objective in Eq.~\eqref{eq_cg}, the balance coefficient $\lambda$ is set to 1 in all main experiments.} For PIHG training, we first train the UNet-based coarse-grained radio map estimation module to capture fundamental propagation patterns and generate a physics-inspired initialization. This stage provides a robust coarse-grained estimate for the subsequent refinement process. In the second stage, we integrate PAGNet and train it while freezing the parameters of the UNet module, thereby accelerating convergence and stabilizing optimization. All experiments are conducted on a GPU server equipped with NVIDIA GeForce RTX 3090 GPUs.

\subsection{Overall Performance}
\renewcommand{\arraystretch}{1.5}   
\begin{table}[t]
\begin{center}
    \caption{Radio overall prediction performance comparison.} \label{tab:predict overall}
    \begin{tabular}{c|c|c|c|c}
    \toprule
    {\textbf{Method}} & \textbf{MSE}\textdownarrow & \textbf{RMSE}\textdownarrow & \textbf{NMSE}\textdownarrow  & \textbf{PSNR}\textuparrow \\
    \hline
    RadioUNet & {0.0283 } & {0.1666 } & {0.5856} & {13.621} \\
    
    AE & {0.0337 } & {0.1751} & {0.8387 } & {12.420} \\
    
    PEFNet & {0.0284} & {0.1566} & \underline{0.5599} & \underline{13.653} \\
    
    PMNet & \underline{0.0281} & \underline{0.1559} & {0.5870 } & {13.646 } \\
    
    UNetDCN & {0.0284 } & {0.1585 } & {0.6081 } & {13.407 } \\
    
    RadioFormer & {0.0474  } & {0.2080  } & {1.0238 } & {10.874 } \\
    
    RadioDiff & {0.0428 } & {0.1932 } & {0.8887 } & {11.793 } \\
    PhyRMDM & {0.0441 } & {0.1921 } & {0.7795 } & {12.043 } \\
    
    \textbf{PIHG} & {\textbf{0.0243 }} & {\textbf{0.1459 }} & {\textbf{0.4241 }} & {\textbf{14.232 }} \\
    
    \textbf{Improv.} & {\textbf{13.49\% }} & {\textbf{6.42\%}} & {\textbf{24.25\%}} & {\textbf{4.2\%}} \\
    
    \bottomrule
    \end{tabular}
\end{center} 
\end{table}

\begin{figure*}[tb]
    \centering
    \vspace{-2mm}
    \subfloat[]{\includegraphics[width=1.7in]{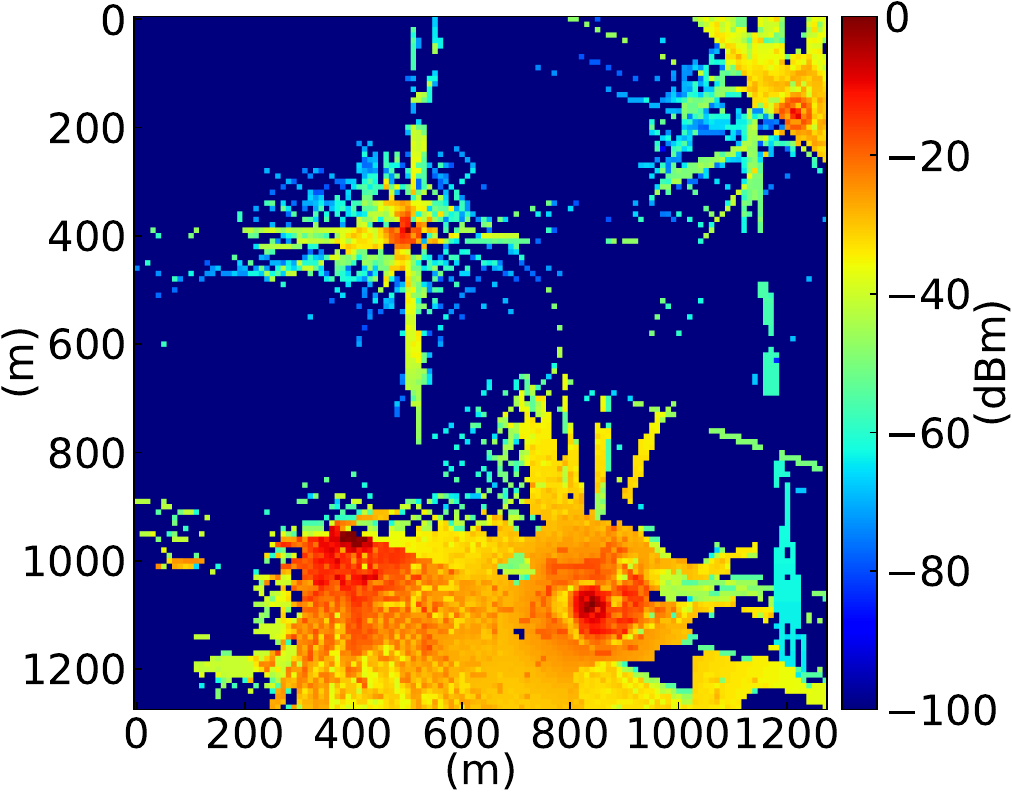}}\label{fig: overall_d}
    \subfloat[]{\includegraphics[width=1.7in]{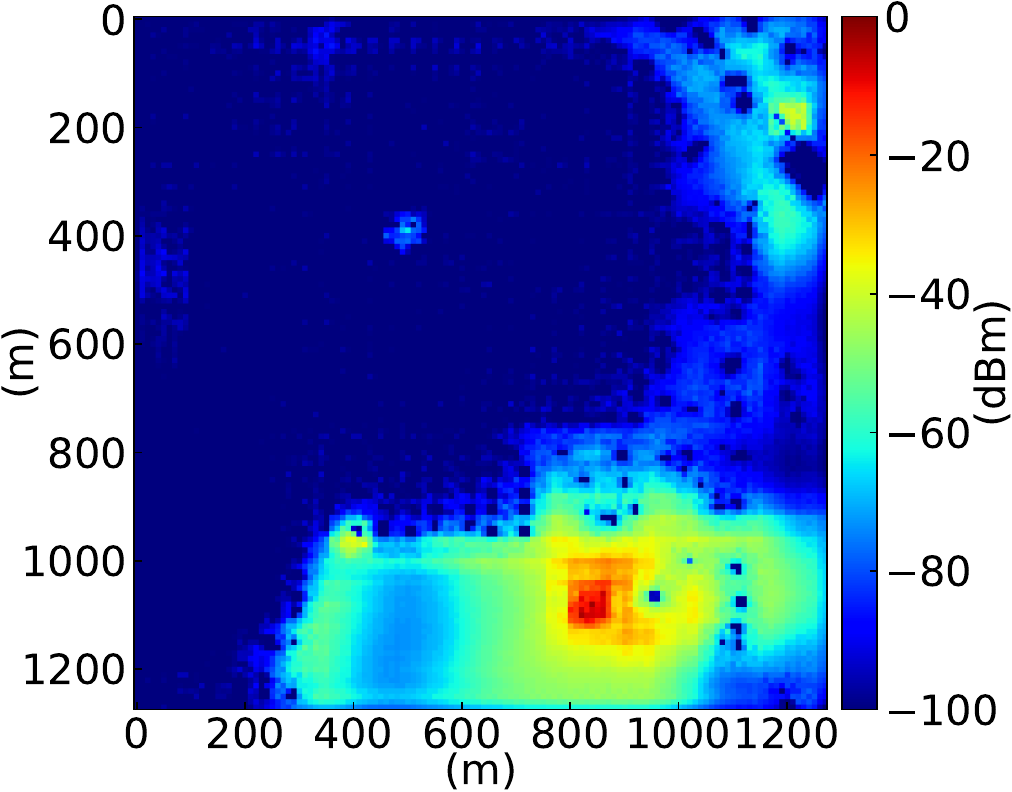}}\label{fig: overall_a}\hfil
    \subfloat[]{\includegraphics[width=1.7in]{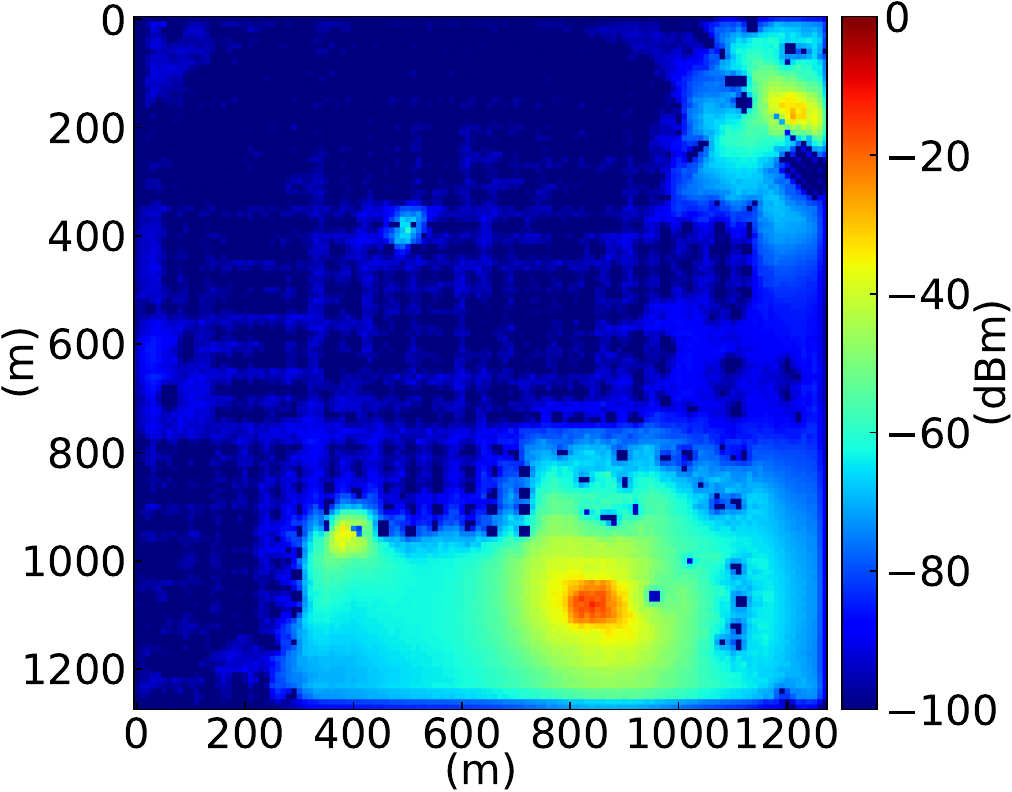}}\label{fig: overall_b}\hfil
    \subfloat[]{\includegraphics[width=1.7in]{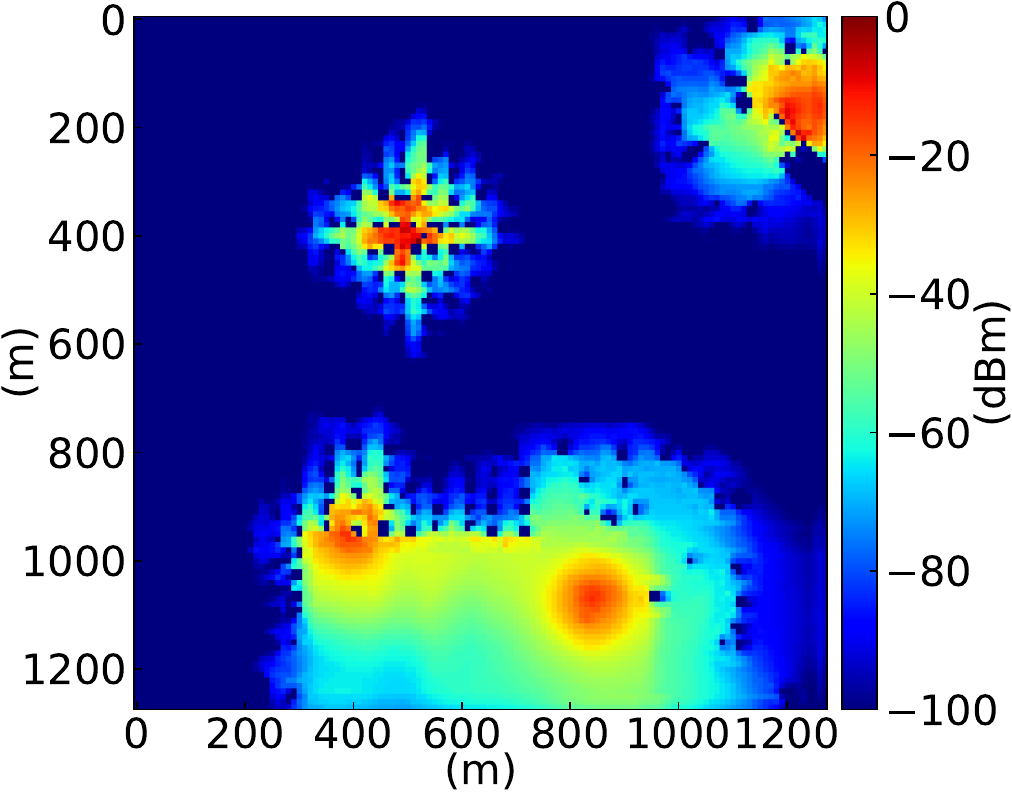}}\label{fig: overall_c}\hfil
    \caption{Visualization: estimated radio map from SpectrumNet dataset. (a) ground truth, (b) radio map estimated by RadioUNet, (c) radio map estimated by PEFNet, (d) radio map estimated by PIHG (Ours).}
    \vspace{-2mm}
    \label{fig: overall}
\end{figure*}

\rev{The overall quantitative results are summarized in Table~\ref{tab:predict overall}. PIHG achieves the best performance across all four metrics. Specifically, relative to the second-best results, PIHG reduces MSE and RMSE by 13.49\% and 6.42\%, respectively, lowers NMSE by 24.25\%, and improves PSNR by 4.2\%. These gains indicate that PIHG produces radio maps that are not only closer to ground truth in absolute error but also preserve higher perceptual fidelity. We attribute these improvements to two key designs: \textit{i}) physical knowledge integration, which anchors predictions to plausible propagation patterns, and \textit{ii}) PAGNet, which performs relation-specific message passing to capture non-Euclidean dependencies in complex environments. The results confirm that combining physical principles with data-driven graph learning yields more accurate radio map prediction.}

Visual comparisons on a dense urban scenario from the SpectrumNet dataset further validate the prediction quality, as shown in Figure~\ref{fig: overall}. Compared to RadioUNet and PEFNet, our PIGH model produces radio maps with significantly more precise boundary delineation in shadowed regions caused by buildings, and exhibits finer consistency with the ground truth in capturing spatial variations of signal strength. These visual improvements confirm the capability of our approach to better represent fine-grained propagation phenomena, such as diffraction and blocking effects, under complex urban settings. The outcomes align well with the quantitative results reported in Table~\ref{tab:predict overall}, reinforcing that our model effectively integrates physical knowledge and spatial relations into the learning process, leading to enhanced accuracy in radio map prediction.

\subsection{Multi-band Performance}
\renewcommand{\arraystretch}{1.5}
\begin{table*}[t]
\small 
\centering
\caption{Radio map prediction performance in various frequency bands.} 
\label{tab: frequency}
\resizebox{1.0\linewidth}{!}
{
    \begin{tabular}{c|c|c|c|c|c|c|c|c|c|c|c|c}
    \hline
    \textbf{Frequency} & \multicolumn{3}{c|}{\textbf{150 MHz}} & \multicolumn{3}{c|}{\textbf{1.5 GHz}} & \multicolumn{3}{c|}{\textbf{3.5G Hz}} & \multicolumn{3}{c}{\textbf{22 GHz}}  \\
    \hline
    \textbf{Method} & {RMSE}\textdownarrow & {NMSE}\textdownarrow & {PSNR}\textuparrow & {RMSE}\textdownarrow & {NMSE}\textdownarrow & {PSNR}\textuparrow & {RMSE}\textdownarrow & {NMSE}\textdownarrow & {PSNR}\textuparrow & {RMSE}\textdownarrow & {NMSE}\textdownarrow & {PSNR}\textuparrow  \\
    \hline
    {RadioUNet} & \underline{0.2125} & \underline{0.4202 } & \underline{12.346} & \underline{0.1574} & \underline{0.3894} & \underline{13.777} & \underline{0.1417} & {0.3990} & \underline{14.183} & {0.1365 } & {1.3301} & {13.649}  \\
    {AE} & {0.2263 } & {0.5484 } & {11.414}  & {0.1736} & {0.5690} & {12.539} &{0.1580} &  {0.6105 } & {12.874 } & {0.1463} & {1.8929} & {12.673}  \\

    {PEFNet} & {0.2182 } & {0.4298} & {12.260} & {0.1612 } & {0.3897} & {13.661} & {0.1418 } & \underline{0.3902} & {14.134}  &\underline{0.1297}  & \underline{1.2010}  & \underline{14.238 }  \\

    {PMNet} & {0.2158  } & {0.4260 }  & {12.344} & {0.1596} & {0.3941}  & {13.718} & {0.1431} & {0.4015} & {14.161} & {0.1332} & {1.3195} & {13.842}  \\
    {UNetDCN} & {0.2108 } &{0.4359 } & {12.265 } &{0.1584 } &{0.4141 } & {13.567 } & {0.1434 } & {0.4251 } & {13.938 } &{0.1355 } & {1.3508 } & {13.626 }  \\
    {RadioFormer} & {0.2700 } &{0.7562 } & {9.904 } &{0.2116 } &{0.7958 } & {10.795 } & {0.2087 } & {0.8007 } & {10.848 } &{0.1568 } & {1.9252 } & {11.746 }  \\
    {RadioDiff} & {0.2449 } &{0.5462 } & {11.033 } &{0.1966 } &{0.5744 } & {11.801 } & {0.1826 } & {0.6127 } & {11.954 } &{0.1658 } & {1.4838 } & {11.833 }  \\
    {PhyRMDM} & {0.2436 } &{0.5633 } & {11.197 } &{0.1952 } &{0.5991 } & {11.925 } & {0.1796 } & {0.6148 } & {12.128 } &{0.1597 } & {1.9932 } & {12.224 }  \\

    \textbf{PIHG} & {\textbf{0.1913 }} & {\textbf{0.3839 }} & {\textbf{13.007 }} & {\textbf{0.1508 }} & {\textbf{0.3833 }} & {\textbf{13.938 }} & {\textbf{0.1377 }} & {\textbf{0.3780 }} & {\textbf{14.265}} & {\textbf{0.1007 }} & {\textbf{0.5879 }} & {\textbf{15.989 }}  \\

    \hline
    \end{tabular}
}%
\end{table*}

We evaluate the performance of radio map prediction on different carrier frequencies, with detailed results provided in Table~\ref{tab: frequency}. Our proposed PIHG consistently achieves the lowest RMSE and NMSE, along with the highest PSNR, across all four frequency bands, i.e., 150 MHz, 1.5 GHz, 3.5 GHz, and 22 GHz. Although performance variation is observed across frequencies, PIHG retains a clear advantage over all baseline models. These results demonstrate the ability of our method to effectively capture frequency-dependent propagation characteristics while maintaining high predictive accuracy over a broad spectrum.

\revtwo{We further evaluate the cross-frequency generalization capability by training the PIHG and baseline models on the low-frequency band data at 150 MHz and testing them on two unseen higher-frequency bands, i.e., 1.5 GHz and 22 GHz. The radio maps used for testing are drawn from held-out geographical regions that do not appear in the training set.} Table~\ref{tab: across_freq} shows that PIHG maintains robust performance even under these unseen frequency bands, consistently outperforming existing methods. These results indicate that our method effectively captures frequency-dependent propagation features, enabling robust performance even when applied to new frequency conditions.

\renewcommand{\arraystretch}{1.5}   
\begin{table}[t]
\large
\centering
\caption{Generalization performance of models trained with data of \revtwo{150 MHz} across other frequency bands.} \label{tab: across_freq}
\resizebox{1.0\linewidth}{!}
{
    \begin{tabular}{c|c|c|c|c|c|c}
    \hline
    \textbf{Frequency} & \multicolumn{3}{c|}{\revtwo{\textbf{1.5 GHz}}} & \multicolumn{3}{c}{\revtwo{\textbf{22 GHz}}} \\
    \hline
     \textbf{Method} & {RMSE}\textdownarrow & {NMSE}\textdownarrow & {PSNR}\textuparrow & {RMSE}\textdownarrow & {NMSE}\textdownarrow & {PSNR}\textuparrow \\
     \hline
     {RadioUNet} & \underline{0.1594 } & \underline{0.4177 } & \underline{13.532 } & {0.1487 } & {1.7649 } & {12.627 } \\
     {AE} & {0.1731 } & {0.5388 } & {12.573  } & {0.1498  } & {1.8533  } & {12.243  } \\
     {PEFNet} & {0.1976  } & {0.7689  } & {11.285  } & {0.1629  } & {2.2575  } & {11.355  } \\
     {PMNet} & {0.1660  } & {0.4486  } & {13.171 } & \underline{0.1305  } & \underline{1.3695  } & \underline{13.627 } \\
     {UNetDCN} & {0.1623 } &{0.4934 } & {13.096 } &{0.1581 } &{1.9904 } & {11.950 }   \\
     {RadioFormer} & {0.2034 } &{0.7714 } & {11.108 } &{0.1595 } &{2.0458 } & {11.527 }   \\
     {RadioDiff} & {0.2111 } &{0.6922 } & {11.134 } &{0.2242 } &{2.6307 } & {9.026 }   \\
     {PhyRMDM} & {0.2244 } &{0.8548 } & {10.582 } &{0.2249 } &{3.8052 } & {8.957 }   \\
     \textbf{PIHG} & {\textbf{0.1549}} & {\textbf{0.4102}} & {\textbf{13.690}} & {\textbf{0.0999}} & {\textbf{0.8258}} & {\textbf{15.712}} \\
    \hline
    \end{tabular}
}
\end{table}

\subsection{Multi-Scenario Performance}
\renewcommand{\arraystretch}{1.5}
\begin{table*}[t]
\small 
\centering
\caption{Radio map prediction performance in various scenarios.} 
\label{tab: terrain}
\resizebox{1.0\linewidth}{!}
{
    \begin{tabular}{c|c|c|c|c|c|c|c|c|c|c|c|c}
    \hline
    \textbf{Scenario} & \multicolumn{3}{c|}{\textbf{Island}} & \multicolumn{3}{c|}{\textbf{Lake}} & \multicolumn{3}{c|}{\textbf{Suburban}} & \multicolumn{3}{c}{\textbf{Rural}}  \\
    \hline
    \textbf{Method} & {MSE}\textdownarrow & {NMSE}\textdownarrow & {PSNR}\textuparrow & {MSE}\textdownarrow & {NMSE}\textdownarrow & {PSNR}\textuparrow & {MSE}\textdownarrow & {NMSE}\textdownarrow & {PSNR}\textuparrow & {MSE}\textdownarrow & {NMSE}\textdownarrow & {PSNR}\textuparrow  \\
    \hline
    {RadioUNet} & {0.0502 } & {0.5450 } & {10.206 } & {0.0382  } & {0.6414 } & {11.161 } & {0.0434  } & {0.3031 } & {10.745 } & {0.0548  } & {0.5117 } & {9.952 }  \\
    {AE} & {0.0532 } & {0.5889 } & {9.981 } & {0.0420} & {0.7786 } & {11.217 } & {0.0441  } & {0.3295 } & {10.670 } & {0.0514  } & {0.4524 } & \underline{10.233 }  \\

    {PEFNet} & \underline{0.0490 } & {0.5394  } & \underline{10.295 } & {0.0391 } & {0.6960 } & \underline{11.354 } & \underline{0.0388 } & \underline{0.2699 } & \underline{11.223 } & {0.0525} & {0.4751 } & {10.152 }  \\

    {PMNet} & {0.0515 } & {0.5335 } & {10.248 } & \underline{0.0374} & \underline{0.5901 } & {11.138 } & {0.0419 } & {0.2943 } & {10.913 } & \underline{0.0533 } & \underline{0.4509 } & {10.216 }  \\
    {UNetDCN} & {0.0565 } &\underline{0.5111 } & {10.100 } &{0.0563 } &{0.5976 } & {11.020 } & {0.0552 } & {0.3276 } & {10.306 } &{0.0617 } & {0.5141 } & {9.822 }  \\
    {RadioFormer} & {0.0711 } &{0.7513 } & {8.790 } &{0.0624 } &{0.9256 } & {8.669 } & {0.0517 } & {0.3972 } & {10.086 } &{0.0640 } & {0.5956 } & {9.329 }  \\
    {RadioDiff} & {0.0657 } &{0.7378 } & {9.542 } &{0.0507 } &{0.8244 } & {11.316 } & {0.0568 } & {0.3709 } & {9.586 } &{0.0688 } & {0.5574 } & {8.981 }  \\
    {PhyRMDM} & {0.0842 } &{0.7727 } & {8.086 } &{0.0948 } &{0.6886 } & {6.257 } & {0.0858 } & {0.5480 } & {7.971 } &{0.0834 } & {0.6783 } & {8.258 }  \\

    \textbf{PIHG} & {\textbf{0.0428}} & {\textbf{0.3949}} & {\textbf{10.884}} & {\textbf{0.0304}} & {\textbf{0.2824}} & {\textbf{13.210}} & {\textbf{0.0348}} & {\textbf{0.2256}} & {\textbf{11.672}} & {\textbf{0.0408}} & {\textbf{0.3331}} & {\textbf{11.266}}  \\

    \hline
    \end{tabular}
}%
\end{table*}


We evaluate radio map prediction performance across four propagation scenarios, including Island, Lake, Suburban, and Rural areas. As shown in Table~\ref{tab: terrain}, all methods achieve the best performance in the obstacle-sparse Lake scenario, while performance degrades in the more complex Suburban scenario due to stronger shadowing and scattering. PIHG consistently outperforms all baselines across scenarios and metrics, achieving lower MSE and NMSE and higher PSNR. These results demonstrate the of PIHG in diverse radio environments.

For cross-scenario generalization, we train all models only on dense urban data and evaluate them on four unseen scenarios: Island, Lake, Suburban, and Rural. As shown in Table~\ref{tab: across_scen}, PIHG consistently achieves the lowest MSE and NMSE and the highest PSNR across all scenarios without fine-tuning. These results demonstrate demonstrates PIHG's ability to learn generalizable radio propagation features that transfer effectively across geographically varied environments, highlighting its strong adaptability and generalization to unseen propagation conditions.

\renewcommand{\arraystretch}{1.5}
\begin{table*}[t]
\small 
\centering
\caption{Generalization performance of models trained on the dense urban scenario across other scenarios.} 
\label{tab: across_scen}
\resizebox{1.0\linewidth}{!}
{
    \begin{tabular}{c|c|c|c|c|c|c|c|c|c|c|c|c}
    \hline
    \textbf{Scenario} & \multicolumn{3}{c|}{\textbf{Island}} & \multicolumn{3}{c|}{\textbf{Lake}} & \multicolumn{3}{c|}{\textbf{Suburban}} & \multicolumn{3}{c}{\textbf{Rural}}  \\
    \hline
    \textbf{Method} & {MSE}\textdownarrow & {NMSE}\textdownarrow & {PSNR}\textuparrow & {MSE}\textdownarrow & {NMSE}\textdownarrow & {PSNR}\textuparrow & {MSE}\textdownarrow & {NMSE}\textdownarrow & {PSNR}\textuparrow & {MSE}\textdownarrow & {NMSE}\textdownarrow & {PSNR}\textuparrow  \\
    \hline
    {RadioUNet} & {0.0566 } & {0.6299  } & {9.759 } & {0.0486  } & {0.5972 } & {9.246 } & {0.0505  } & {0.3417 } & {10.229 } & {0.0542 } & {0.4842 } & {10.076 }  \\
    {AE} & {0.0531 } & {0.6257 } & {10.119  } & \underline {0.0443  } & {0.6423  } & {9.182 } & {0.0435 } & {0.3193 } & {10.752 } & {0.0512 } & {0.4659 } & {10.255 }  \\
    {PEFNet} & \underline{0.0475  } & \underline{0.4726  } & \underline{10.533  } & {0.0515 } & \underline{0.4472  } & {8.636 } & {0.0430  } & \underline{0.2710  } & {10.936  } & \underline{0.0478  } & \underline{0.3901  } & \underline{10.667 }  \\
    {PMNet} & {0.0523  } & {0.6120  } & {10.248  } & {0.0483 } & {0.5636 } & \underline{9.740  } & \underline{0.0423  } & {0.3105 } &  \underline{10.972  } & {0.0533   } & {0.4509  } & {10.217  }  \\
    {UNetDCN} & {0.0558 } &{0.5684 } & {10.442 } &{0.0543 } &{0.5620 } & {9.116 } & {0.0473 } & {0.3569 } & {10.512 } &{0.0544 } & {0.5041 } & {9.990 }  \\
    {RadioFormer} & {0.0660 } &{0.6521 } & {8.852 } &{0.0725 } &{0.6644 } & {6.828 } & {0.0703 } & {0.4458 } & {8.622 } &{0.0714 } & {0.6239 } & {8.810 }  \\
    {RadioDiff} & {0.0759 } &{0.7728 } & {8.376 } &{0.0662 } &{0.6411 } & {8.377 } & {0.0704 } & {0.4750 } & {8.687 } &{0.0764 } & {0.6811 } & {8.511 }  \\
    {PhyRMDM} & {0.0857 } &{0.6782 } & {8.288 } &{0.1099 } &{0.6674 } & {5.773 } & {0.1030 } & {0.6140 } & {7.271 } &{0.0966 } & {0.7011 } & {7.847 }  \\
    
    \textbf{PIHG} & {\textbf{0.0449}} & {\textbf{0.3893}} & {\textbf{10.819 }} & {\textbf{0.0284}} & {\textbf{0.3206}} & {\textbf{12.000}} & {\textbf{0.0355}} & {\textbf{0.2404}} & {\textbf{11.889}} & {\textbf{0.0436}} & {\textbf{0.3624}} & {\textbf{11.117}}  \\

    \hline
    \end{tabular}
}%
\end{table*}

\begin{figure}[tb]
    \centering
    \vspace{-2mm}
 \includegraphics[width=0.8\linewidth]{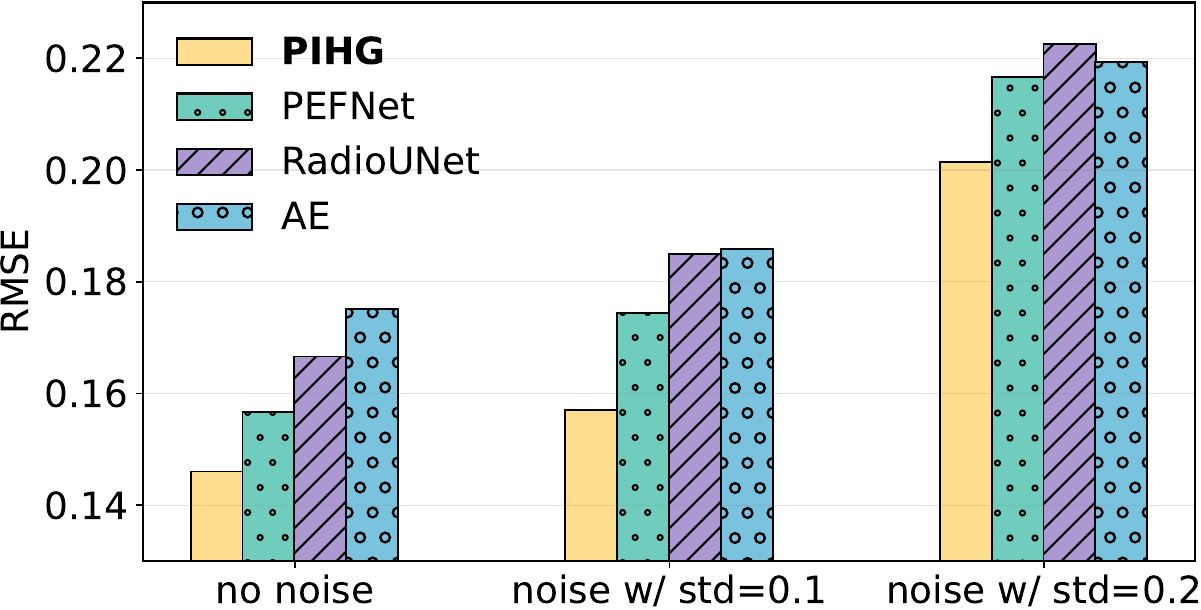}
 \vspace{-2mm}
    \caption{Performance analysis under noisy conditions. `std' denotes standard deviation.}
    \vspace{-2mm}
    \label{fig_noisie_bar}
\end{figure}


\begin{table}[tb]
    \centering      
    \large
    \rev{
    \caption{Cross-dataset Generalization Performance.}   
     \renewcommand{\arraystretch}{1.2} 
 \resizebox{1.0\linewidth}{!}
 {
     \begin{tabular}{l|c|c|c|c|c|c}
     \toprule
     \textbf{Dataset} & \multicolumn{2}{c|}{\textbf{SpectrumNet}} & \multicolumn{2}{c|}{\textbf{RadioMapSeer}} & \multicolumn{2}{c}{\textbf{UrbanRadio}}\\
     \hline
     \textbf{Method} & {RMSE}\textdownarrow  & {NMSE}\textdownarrow & {RMSE}\textdownarrow & {NMSE}\textdownarrow  & {RMSE}\textdownarrow & {NMSE}\textdownarrow\\
     \hline
      RadioUNet &0.1666 &0.5856   &\underline{0.2212}    &\underline{0.6298} 	&\underline{0.2311} 	&\underline{0.5612} 
 \\
      PEFNet &\underline{0.1566} &\underline{0.5599}   &0.2444   &0.7620 	&0.2494 	&0.6776 
 \\
      PMNet &0.1559	&0.5870	&0.2465 	&0.8037 	&0.2649 	&0.7434 
 \\
      \textbf{PIHG}  &\textbf{0.1459}  &\textbf{0.4241}   &\textbf{0.1832}   &\textbf{0.5840} 	&\textbf{0.1871} 	&\textbf{0.4637}  \\
     \bottomrule   
     \end{tabular}
     
      \vspace{-2mm}
     \label{tab:cross_dataset} 
     }
    }
\end{table}

\begin{figure}[tb]
    \centering
    \vspace{-2mm}
 \includegraphics[width=0.8\linewidth]{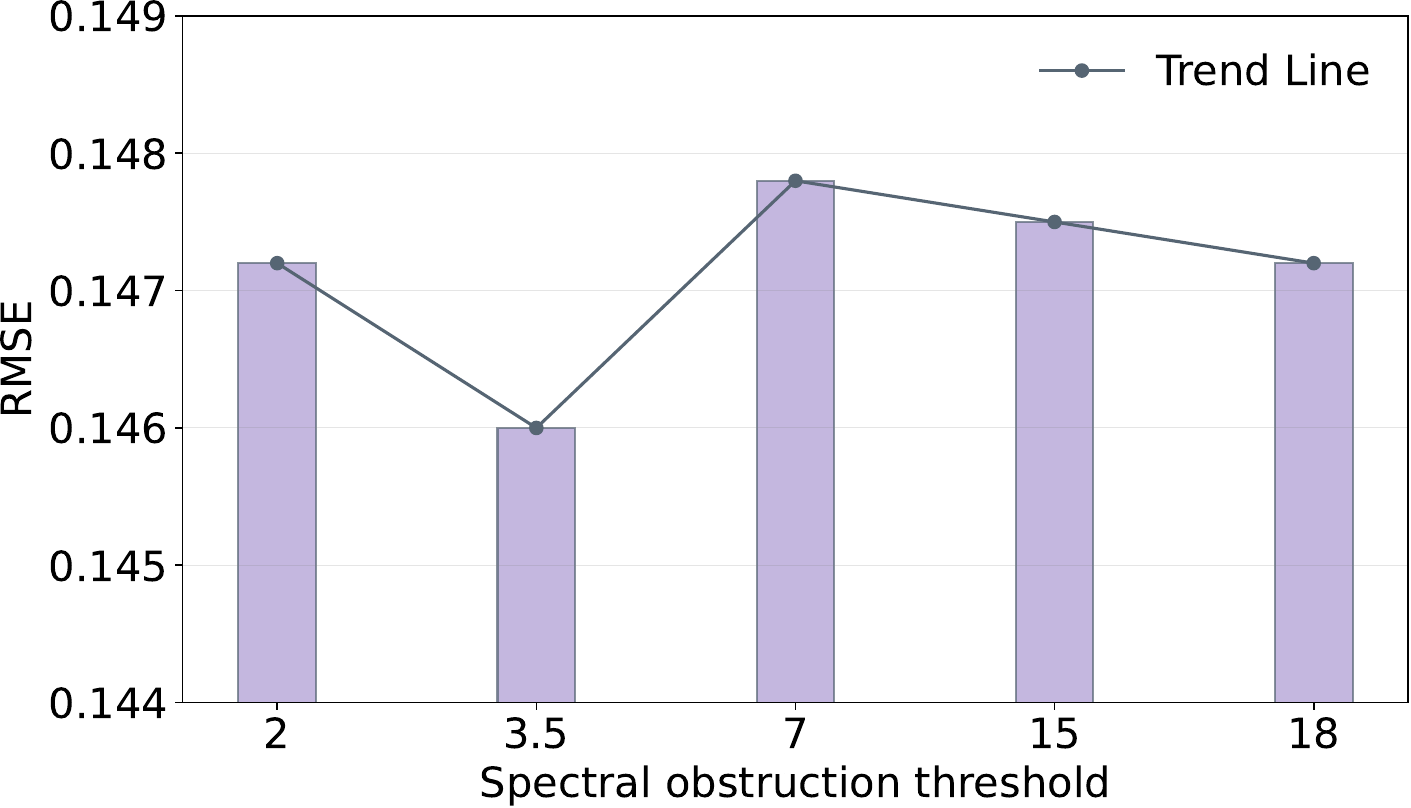}
 \vspace{-2mm}
    \caption{\rev{Performance analysis with different spectral obstruction threshold.}}
    \vspace{-2mm}
    \label{fig: depth_bar}
\end{figure}

\subsection{Ablation Study}
\revtwo{We conduct an ablation study to assess the contributions of the key components of PIHG. To clearly describe the ablated components, we use the term \textit{physics-inspired learning (PIL)} to denote the incorporation of physical knowledge derived from the VIE formulation into the coarse-grained estimation module. Specifically, we compare the full PIHG model with four variants: \textit{i) w/o PIL:} removing the VIE-inspired physical knowledge from the coarse-grained estimation module while retaining its data-driven UNet components and PAGNet for graph-based refinement; \textit{ii) w/o PAGNet:} removing the PAGNet module while retaining the coarse-grained estimation module; \textit{iii) w/o (PIL+PAGNet):} removing both the VIE-inspired physical knowledge and PAGNet, yielding a purely data-driven UNet architecture that uses only the building layout and transmitter locations; and \textit{iv) w/o Hetero:} replacing PAGNet with a conventional Graph Attention Network (GAT). All variants are trained from scratch under identical training settings and differ only in the components that are removed or replaced.}

\begin{figure*}[tb]
    \centering
    \vspace{-2mm}
    \subfloat[]{\includegraphics[width=1.7in]{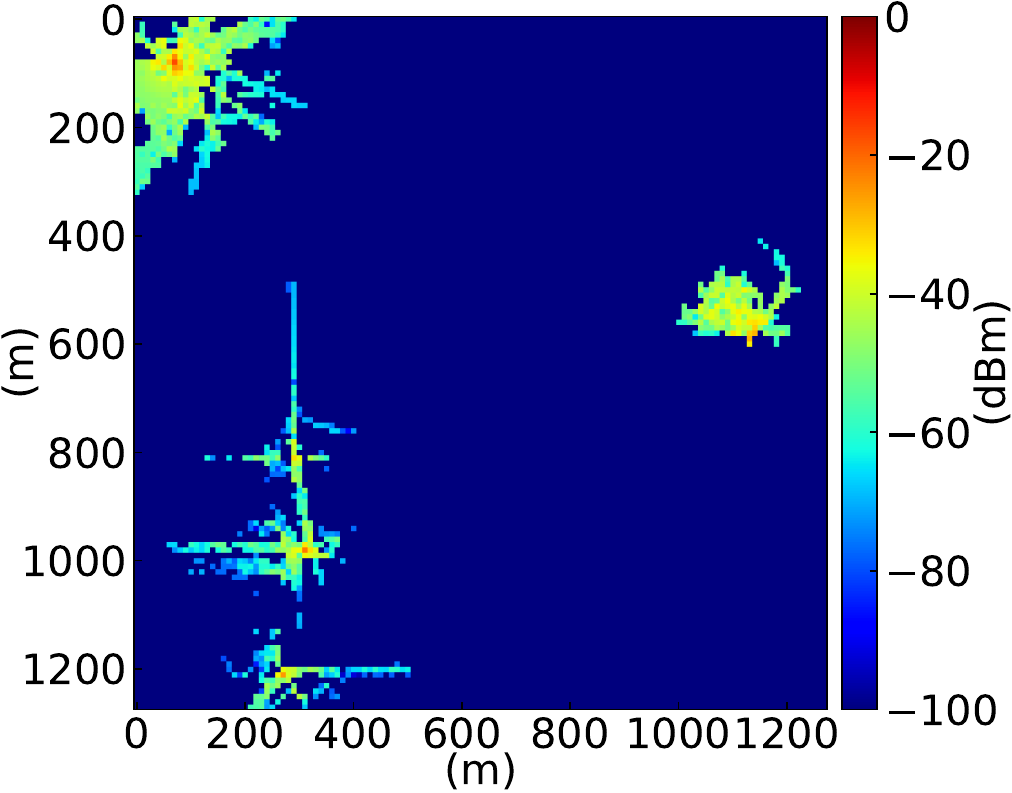}}\label{fig: ablation_d}
    \subfloat[]{\includegraphics[width=1.7in]{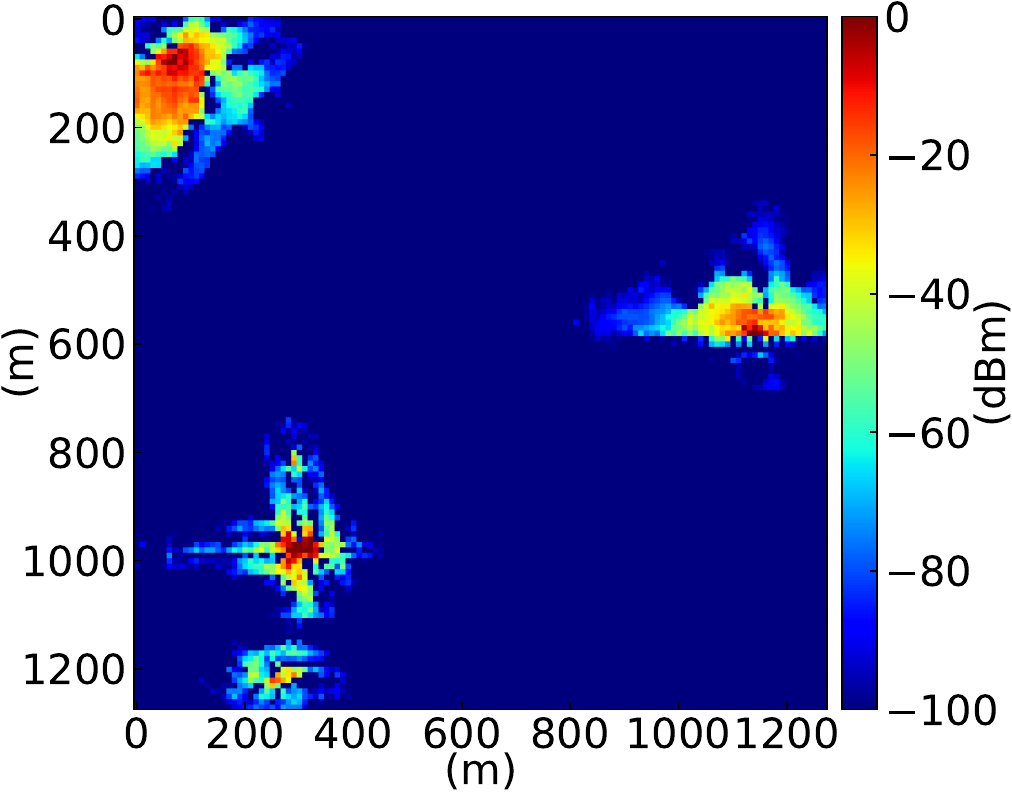}}\label{fig: ablation_a}\hfil
    \subfloat[]{\includegraphics[width=1.7in]{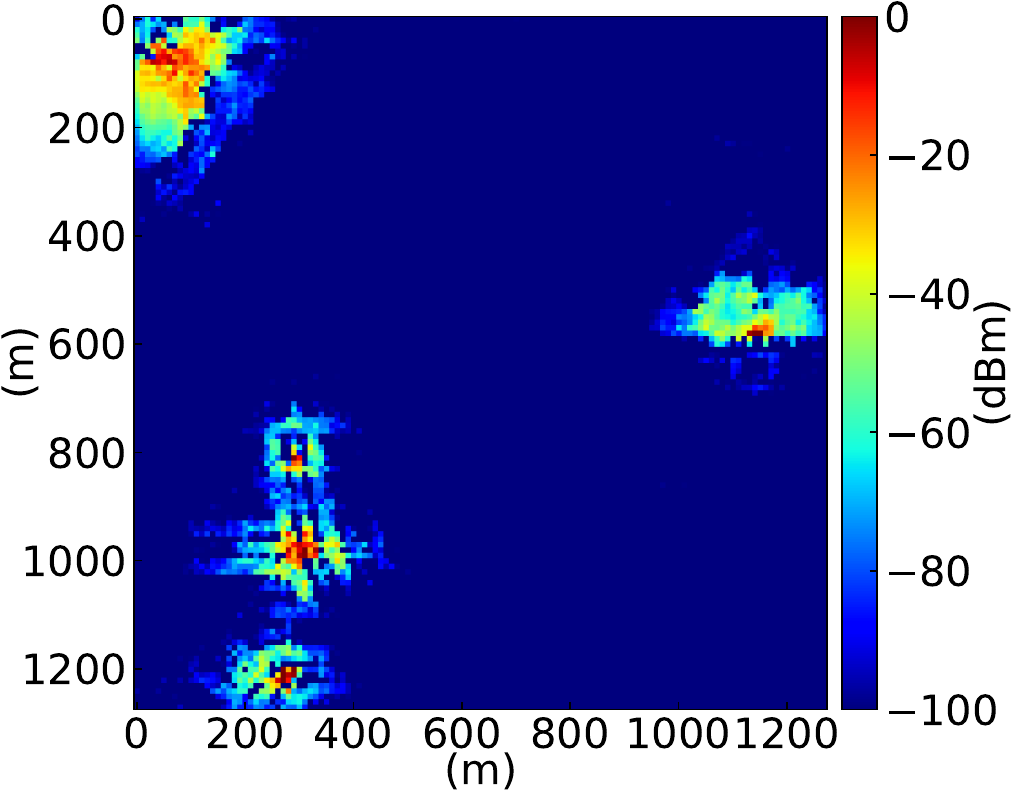}}\label{fig: ablation_b}\hfil
    \subfloat[]{\includegraphics[width=1.7in]{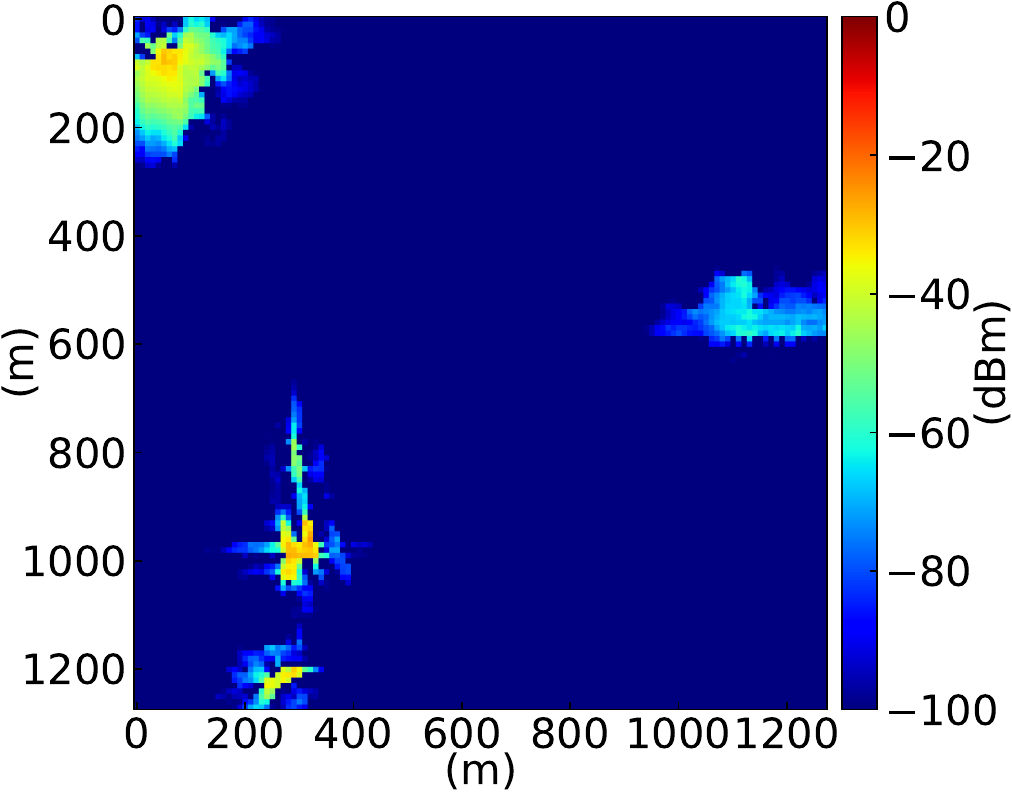}}\label{fig: ablation_c}\hfil
    \caption{Visual comparison of predicted radio maps using various PIHG variants. (a) ground truth, (b) radio map predicted by PIHG w/o (\revtwo{PIL}+PAGNet), (c) radio map predicted by PIHG w/o PAGNet, (d) radio map predicted by PIHG.}
    \vspace{-2mm}
    \label{fig: ablation}
\end{figure*}

The results show that removing PAGNet leads to a larger performance drop than removing physical knowledge, indicating the greater contribution of relation-aware graph learning. The full removal of both PIL and PAGNet components results in the worst performance, confirming their complementary benefits. Moreover, replacing PAGNet with GAT degrades performance, highlighting the importance of heterogeneous relation modeling. Figure~\ref{fig: ablation} provides qualitative comparisons. The variant without both PIL and PAGNet shows significant distortion and loss of structural details, while removing only PAGNet yields moderate improvement. The full PIHG achieves the closest match to the ground truth, accurately capturing both global patterns and fine-grained details, demonstrating the effectiveness of jointly integrating physical knowledge and heterogeneous graph learning.

\renewcommand{\arraystretch}{1.5}   
\begin{table}[t]
\large
\centering
\revtwo{\caption{Ablation study of PIHG. `PIL' denotes physics-inspired learning. `Hetero' denotes heterogeneity.}}
\label{tab: ablation}
\resizebox{1.0\linewidth}{!}
{
    \begin{tabular}{l|c|c|c|c}
    \hline
    {\textbf{Method}} & \textbf{MSE}\textdownarrow & \textbf{RMSE}\textdownarrow & \textbf{NMSE}\textdownarrow & \textbf{PSNR}\textuparrow \\
    \hline
    
    PIHG w/o \revtwo{PIL} & {0.0254} & {0.1500} & {0.4923}  & {13.843}\\
    PIHG w/o PAGNet & {0.0263} & {0.1542} & {0.5103}  & {13.686}\\
    PIHG w/o (\revtwo{PIL}+PAGNet) & {0.0288} & {0.1585} & {0.5867}  & {13.571}\\
    PIHG w/o Hetero & {0.0260} & {0.1527} & {0.4545}  & {13.876}\\
    \textbf{PIHG} & {0.0243} & {0.1459} & {0.4241}  & {14.232}\\
    \hline
    \end{tabular}
}
 
\end{table}

\revtwo{We further examine the design of the coarse-grained estimation
module by comparing four variants in Table~\ref{tab_cablation}:
\textit{i) Direct Field-to-Map}, which retains the VIE-constrained
UNet-1 and directly converts the field
estimated by UNet-1 into a radio map without UNet-2; \textit{ii) Single End-to-End UNet}, which uses a parameter-matched
single UNet to directly predict the radio map; \textit{iii) Two-UNet w/o PIL},
which retains the two-UNet cascade but removes the VIE-based physical
knowledge; and \textit{iv) Two-UNet w/ PIL}, which retains the complete coarse-grained
estimation module. PAGNet is excluded from these four variants to
isolate the coarse stage.}
\revtwo{As reported in Table~\ref{tab_cablation}, Two-UNet w/ PIL achieves the
best performance, with an MSE of $0.0263$, compared with $0.0734$ for
Direct Field-to-Map, $0.0285$ for Single End-to-End UNet, and $0.0288$
for Two-UNet w/o PIL. These results verify the effectiveness of both
the learned correction provided by UNet-2 and the VIE-inspired physical
knowledge. }

\renewcommand{\arraystretch}{1.5}   
\begin{table}[t]
\large
\centering

\caption{\revtwo{Controlled comparison of coarse-grained estimation
architectures. The four coarse-stage variants exclude PAGNet, while
the complete PIHG is reported for reference.}}
\label{tab_cablation}
\resizebox{1.0\linewidth}{!}
{
\revtwo{
    \begin{tabular}{l|c|c|c|c}
    \hline
    
    {\textbf{Method}} & \textbf{MSE}\textdownarrow & \textbf{RMSE}\textdownarrow & \textbf{NMSE}\textdownarrow & \textbf{PSNR}\textuparrow \\
    \hline
    Direct Field-to-Map & {0.0734} & {0.2472} & {1.0000}  & {9.938}\\
    Single E2E UNet & {0.0285} & {0.1676} & {0.5866 }  & {13.371}\\
    Two-UNet w/o PIL & {0.0288} & {0.1585} & {0.5867}  & {13.571}\\
    Two-UNet w/ PIL &  {0.0263} & {0.1542} & {0.5103}  & {13.686}\\
    \textbf{PIHG} & {0.0243} & {0.1459} & {0.4241}  & {14.232}\\
    \hline
   
    \end{tabular}
     }
}
 
\end{table}

\subsection{Robustness Analysis}
We evaluate the practical robustness of PIHG under diverse conditions, including different noise levels, transmitter configurations, and datasets. 

\textbf{Performance under Noise Conditions}.
In practical radio measurement campaigns, collected radio maps are often corrupted by noise due to hardware imperfections and environmental disturbances. \revtwo{To simulate such measurement noise, we add Gaussian noise with standard deviations of 0.1 and 0.2 to the ground-truth radio maps in the test set, which serve as the noisy evaluation targets.} Results in Figure~\ref {fig_noisie_bar} show that all methods degrade as the noise level increases, while PIHG consistently outperforms all baselines under various noise settings. These results demonstrate the robustness and reliability of PIHG for practical radio map prediction.

\begin{figure}[tb]
    \centering
 \includegraphics[width=0.8\linewidth]{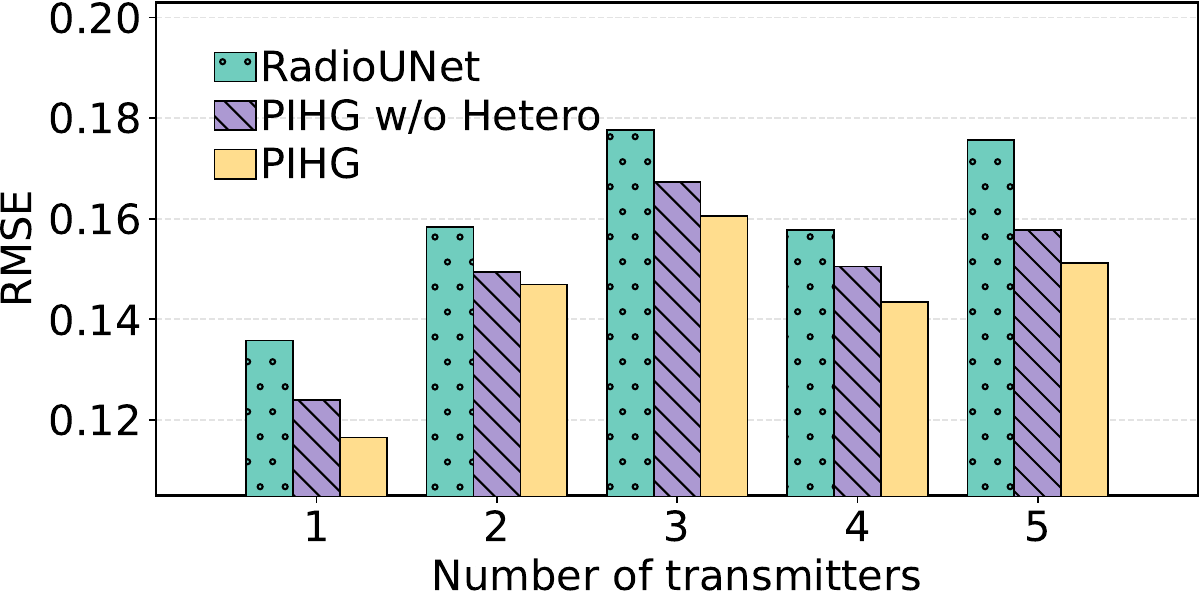}
 \vspace{-2mm}
    \caption{\revtwo{Performance comparison with varying numbers of transmitters.}}
    \label{fig_tx}
\end{figure}

\begin{figure}[tb]
    \centering
 \includegraphics[width=0.8\linewidth]{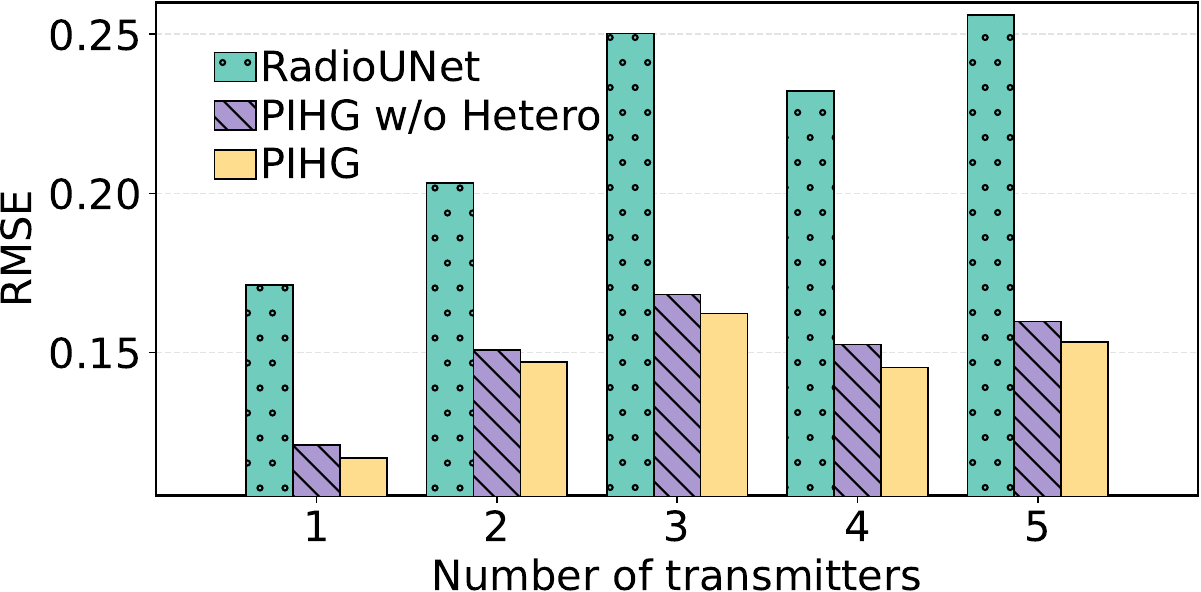}
    \caption{\revtwo{Performance comparison across different numbers of transmitters when trained on a single-transmitter dataset.}}
    \label{fig_tx_unseen}
\end{figure}

\textbf{Performance under Varying Numbers of Transmitters}.
\revtwo{We evaluate the robustness of PIHG under different transmitter
deployments. As shown in Fig.~\ref{fig_tx}, PIHG consistently achieves
the lowest RMSE across all transmitter counts from one to five.
Compared with RadioUNet, PIHG reduces the RMSE by approximately
$7.3\%$--$14.2\%$, while its improvement over PIHG w/o Hetero ranges
from approximately $1.7\%$ to $6.0\%$. All methods perform best in
single-transmitter scenes and exhibit similar trends as the transmitter
count changes. These consistent improvements demonstrate the robustness
of PIHG across different transmitter deployments.}

\revtwo{We further conduct an experiment to evaluate generalization across different numbers of transmitters. All methods are trained exclusively on single-transmitter samples and evaluated on test subsets containing one to five transmitters with unseen building layouts. As shown in Fig.~\ref{fig_tx_unseen}, PIHG achieves the lowest RMSE on both the single-transmitter subset and all unseen multi-transmitter subsets. Although the prediction errors increase when transferring to multi-transmitter configurations, PIHG consistently outperforms
RadioUNet and PIHG w/o Hetero, demonstrating better generalization to unseen transmitter counts.}

\rev{
\textbf{Cross-dataset Performance}. 
We conduct cross-dataset experiments to evaluate the generalization ability of the proposed method under distribution shift. The model is trained on the SpectrumNet dataset and evaluated on the RadioMapSeer dataset\footnote{\url{https://radiomapseer.github.io/}} and the UrbanRadio\footnote{\url{https://github.com/UNIC-Lab/UrbanRadio3D}}. These two datasets are constructed from real-world urban layouts extracted from OpenStreetMap and provides simulated radio maps for path loss prediction. Compared to SpectrumNet, these two datasets exhibit different scene configurations and data generation pipelines, introducing a clear distribution gap. The cross-dataset generalization performance is reported in Table~\ref{tab:cross_dataset}. As shown in Table~\ref{tab:cross_dataset}, all methods exhibit performance degradation under distribution shift. Nevertheless, PIHG achieves the best RMSE of 0.1832 on RadioMapSeer and 0.1871 on UrbanRadio, along with competitive NMSE results, demonstrating stronger robustness. PIHG also shows relatively smaller RMSE degradation compared to most baselines across both datasets, indicating better generalization capability. We attribute this improvement to the incorporation of propagation-related physical knowledge in PIHG, which guides the model toward learning physically consistent patterns and enhance robustness under distribution shift.
}

\subsection{Parameter Sensitivity Analysis}
\revtwo{We investigate the sensitivity of PIHG to the balance
coefficient $\lambda$ in the coarse-grained learning objective in
Eq.~\eqref{eq_cg}. We evaluate $\lambda\in\{0.01,1,100\}$ while keeping
all other settings unchanged, and report the results in
Table~\ref{tab_lambda}. When $\lambda=0.01$, the data-consistency term is
substantially downweighted, causing the model to overemphasize VIE
consistency and resulting in an RMSE of 0.2192 and an NMSE of 1.1055.
When $\lambda=100$, the data-consistency term dominates and weakens the
contribution of the VIE-based component, producing an RMSE of 0.1529.
PIHG achieves the best performance at $\lambda=1$, indicating the most
effective balance between VIE consistency and data fitting.}

\renewcommand{\arraystretch}{1.5}   
\begin{table}[t]
\centering
\caption{\revtwo{Impact of $\lambda$ on PIHG prediction performance.}}
\label{tab_lambda}
\revtwo{
\begin{tabular}{l|c|c|c|c}

\hline
{\textbf{$\lambda$}} & \textbf{MSE}\textdownarrow & \textbf{RMSE}\textdownarrow & \textbf{NMSE}\textdownarrow & \textbf{PSNR}\textuparrow \\
\hline

$\lambda=0.01$ & {0.0540} & {0.2192} & {1.1055}  & {10.537}\\
$\lambda=1$ & {0.0243} & {0.1459} & {0.4241}  & {14.232}\\
$\lambda=100$ & {0.0265} & {0.1529} & {0.4846}  & {13.786}\\
\hline

\end{tabular}
}
\end{table}

We further investigate the effect of the spectral obstruction threshold $\tau_{o}$ in the physics-aware edge construction process. As shown in Figure~\ref{fig: depth_bar}, although a best-performing value can be observed, the overall performance remains relatively stable across a wide range of $\tau_{o}$, indicating that the model is not sensitive to the specific choice of this parameter. This robustness suggests that the proposed approach does not rely critically on precise threshold selection, but benefits from the joint contribution of multiple physically motivated components. As a result, the model maintains consistent performance across varying settings without requiring extensive parameter tuning.

\revtwo{
\subsection{Runtime Analysis}
In practical implementation, the transmitter-to-grid path calculations of SOM and local graph blocks can be processed independently, allowing graph construction to be parallelized for improved efficiency. We therefore report the graph-construction time using both serial and parallel implementations. As the region size increases from $64\times64$ to $1024\times1024$, the serial graph-construction time increases from approximately $0.3066$~s to $1172.591$~s, reflecting the increased computational cost associated with the numbers of spatial grids and path samples. With parallel computation, the corresponding runtime increases from approximately $0.0026$~s to $0.4853$~s. Meanwhile, the model-inference time increases from approximately $0.29$~s to $2.74$~s. The graph only needs to be constructed once for a given environment and frequency configuration and can be reused for subsequent inference. These results demonstrate the practical scalability of PIHG for large prediction regions.} 

\begin{figure}[tb]
    \centering
    \includegraphics[width=0.8\linewidth]{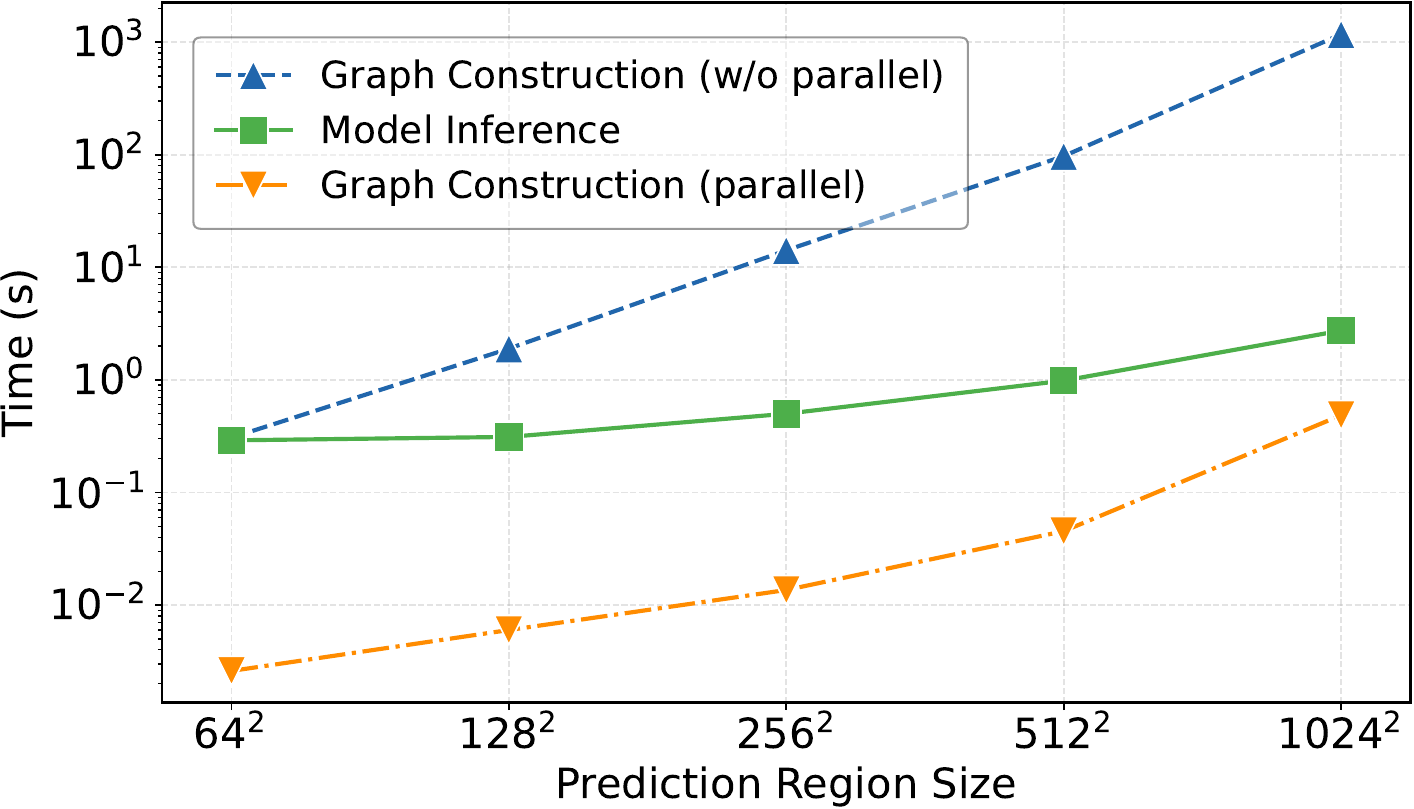}
    \caption{\rev{Inference time under different prediction region sizes.}}
    \label{fig: runtime}
    \vspace{-2mm}
\end{figure}

\begin{figure}[tb]
    \centering
    \vspace{-2mm}
    
    \begin{tabular}{@{}l@{\hspace{0.05\linewidth}}l@{}}
        \subfloat[scene]{\includegraphics[width=1.4in]{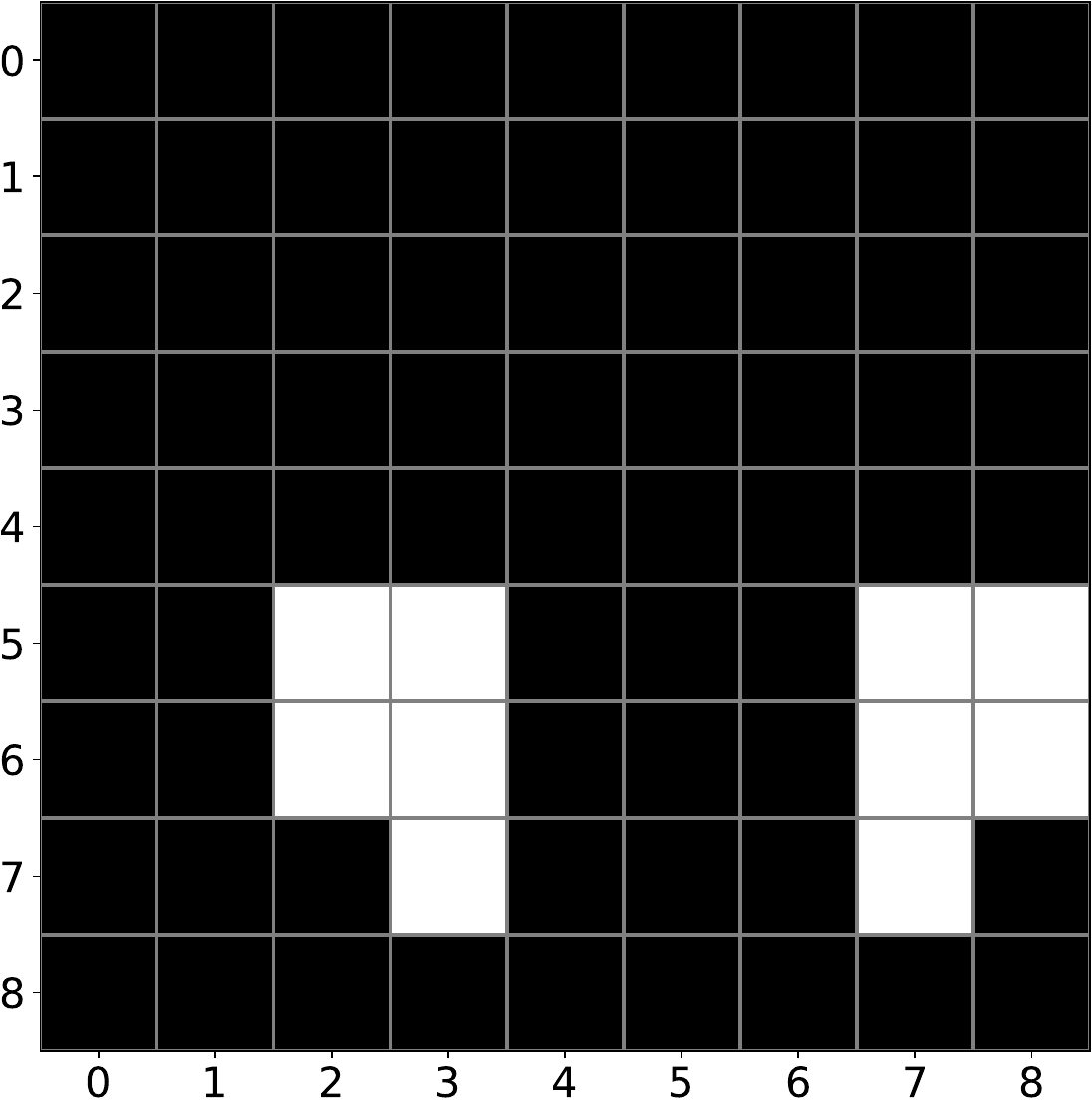}}
        &
        \subfloat[graph of scene]{\includegraphics[width=1.4in]{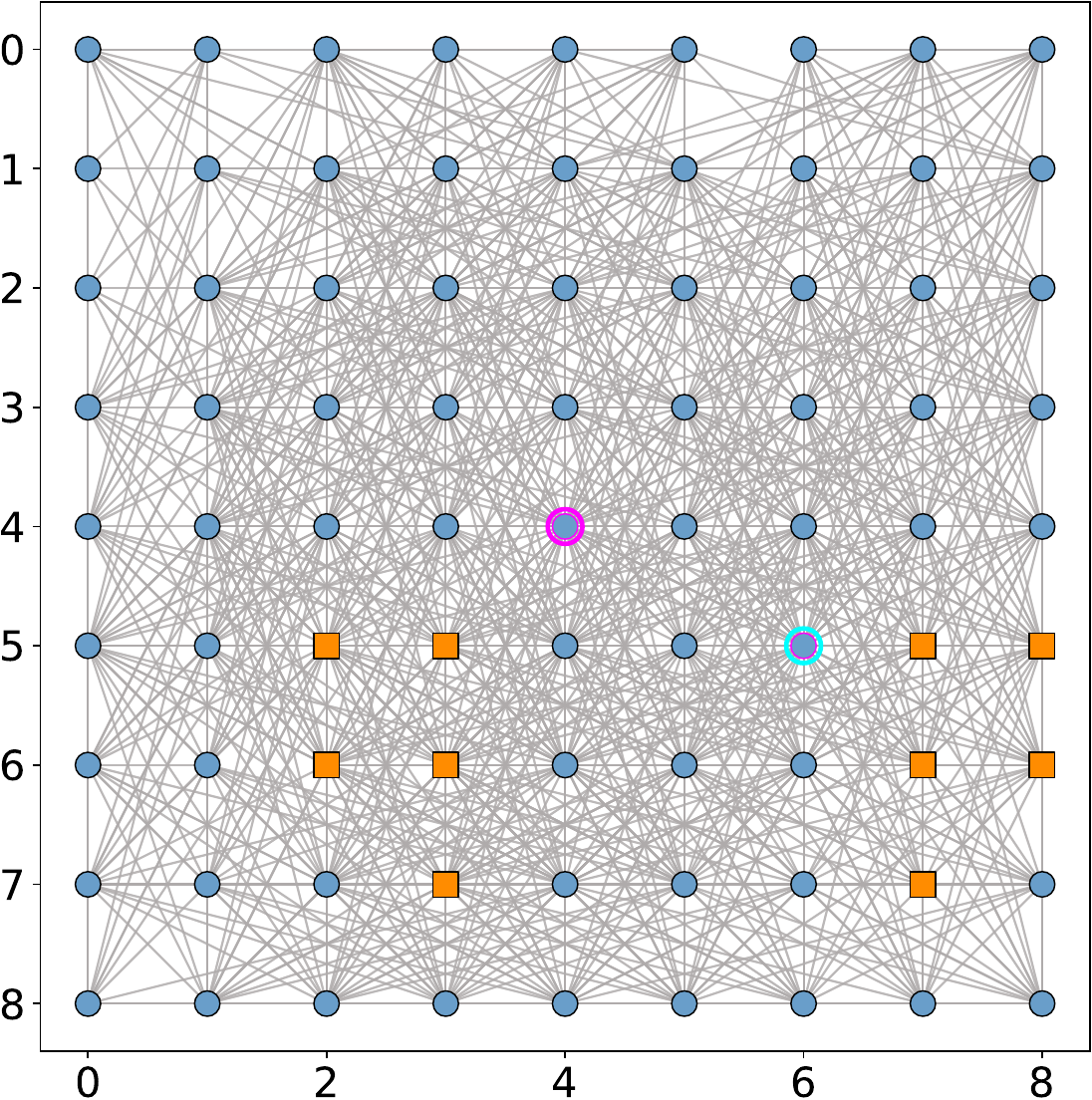}}
        \\[4pt]
        \subfloat[graph attention of node 1]{\includegraphics[width=1.4in]{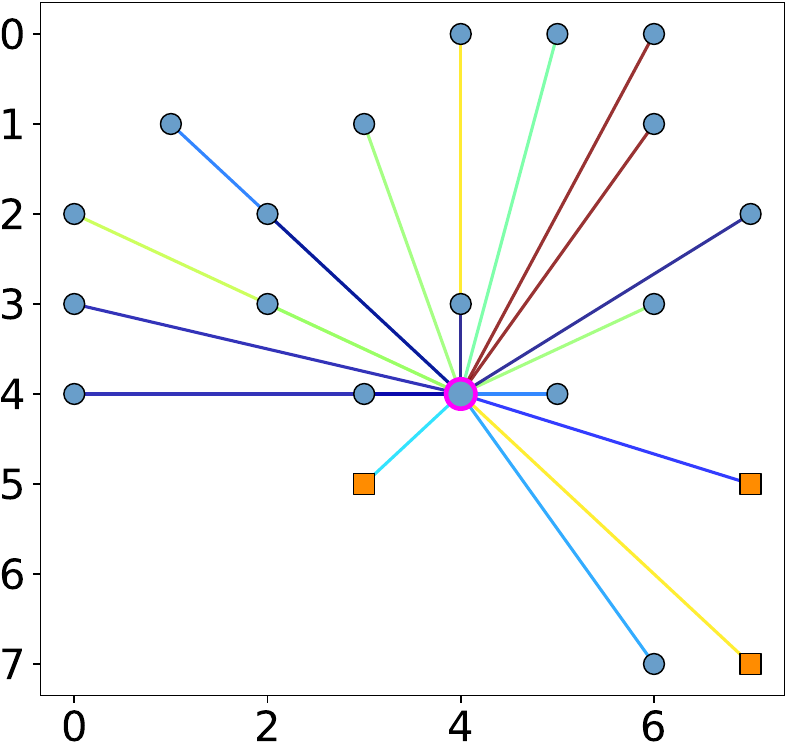}}
        &
        \subfloat[graph attention of node 2]{\includegraphics[width=1.85in]{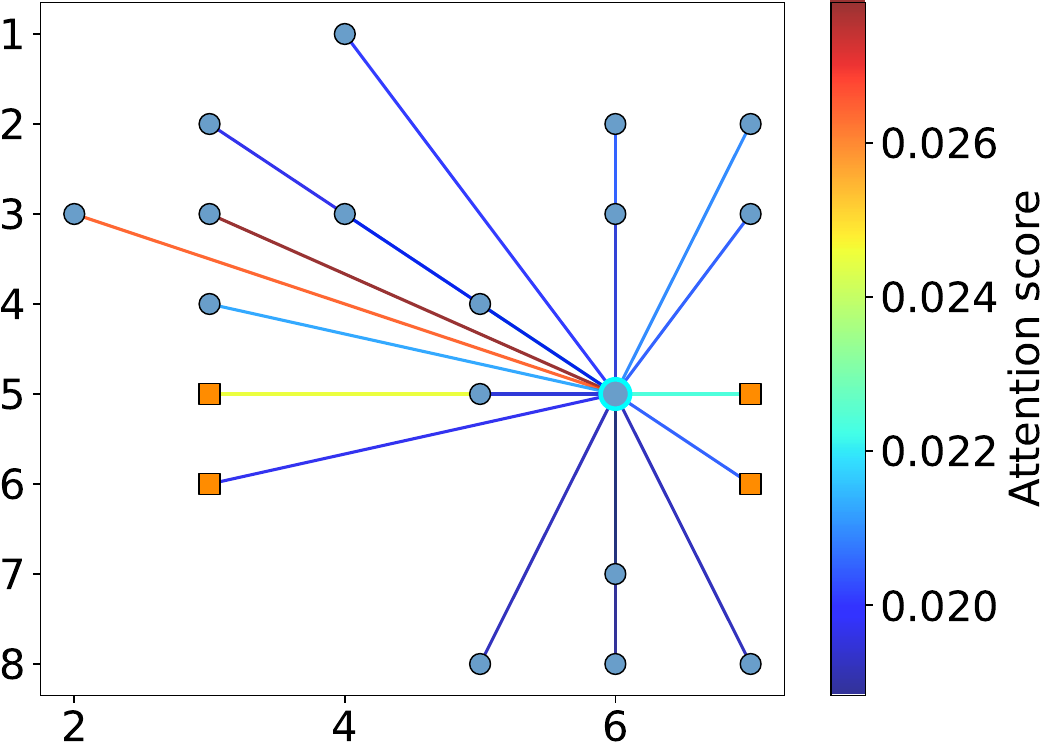}}
    \end{tabular}
    
    \caption{\rev{Graph attention visualization.}}
    \vspace{-2mm}
    \label{fig: graph_attention}
\end{figure}

\rev{
\subsection{Graph Attention Visualization}
We further visualize the learned graph attention in a local region for interpretability. As shown in Figure~\ref{fig: graph_attention}(a) and Figure~\ref{fig: graph_attention}(b), we present the scene layout and the corresponding heterogeneous graph. Figure~\ref{fig: graph_attention}(c) and Figure~\ref{fig: graph_attention}(d) show the local attention weights of two receiver nodes, with edge colors indicating attention scores. The learned attention is not uniformly distributed over all neighbors but concentrates on a subset of informative nodes around each target receiver. Moreover, the two receiver nodes exhibit different attention patterns. Node 1 attends to nodes distributed across multiple directions, while node 2 focuses on a few nearby nodes within a specific angular sector. These observations indicate that the graph neural network adaptively adjusts relation importance according to the local environment and propagation conditions. Although the attention weights do not represent explicit physical paths, they provide qualitative evidence that the proposed graph captures propagation-relevant dependencies among heterogeneous entities.
}

\section{Conclusions} \label{sec6}
In this paper, we proposed PIHG, a physics-inspired heterogeneous graph neural network framework for accurate and generalizable multi-band radio map prediction. PIHG integrates physical propagation knowledge into both the network architecture and the graph construction process, enabling a closer coupling between physical priors and data-driven learning. Extensive experiments on a large-scale multi-band dataset demonstrate that PIHG consistently outperforms state-of-the-art baselines across multiple frequency bands and propagation environments, achieving superior prediction accuracy and robustness. 
\rev{PIHG still has limitations. The current evaluation is primarily conducted on simulation-based datasets, which, despite covering diverse environments and frequency bands, may not fully account for certain propagation effects and measurement uncertainties in real-world scenarios. Although the proposed PIHG incorporate physical knowledge and adopts graph-based abstraction to model propagation behavior, the fine-grained propagation mechanisms such as small-scale fading remains unsolved. Future work will focus on including real-world measurement for evaluation and incorporating more refined propagation factors to further enhance model fidelity and practical applicability.}


\bibliographystyle{IEEEtran}
\bibliography{ref}

\end{document}